\documentclass[12pt]{amsart}
\usepackage[utf8]{inputenc}

\usepackage{amsmath}
\usepackage{amsfonts}
\usepackage{physics}
\usepackage{graphicx}
\usepackage{float}
\usepackage{graphicx} 
\usepackage{subcaption}
\usepackage[english]{babel}
\usepackage{amsthm}
\usepackage{xcolor}
\usepackage{comment}
\usepackage{enumitem}
\usepackage[toc,page]{appendix}

\setlist[enumerate,1]{label=\roman*), ref=\roman*)}

\newtheorem{theorem}{Theorem}[section]
\newtheorem{corollary}[theorem]{Corollary}
\newtheorem{assumption}[theorem]{Assumption}
\newtheorem{definition}[theorem]{Definition}
\newtheorem{lemma}[theorem]{Lemma}
\newtheorem{example}[theorem]{Example}

\theoremstyle{remark}
\newtheorem{remark}[theorem]{Remark}

\newcommand{\smartref}[2]{%
  \hyperref[#2]{~\ref*{#1}~\ref*{#2}}%
}
\usepackage[colorlinks=true, allcolors=blue]{hyperref}
\usepackage{braket}
\allowdisplaybreaks 
\usepackage[a4paper, total={6in, 8in}]{geometry}

\numberwithin{equation}{section}

\title[Spectral distribution functions for mean-field quantum dynamics]{On Spectral Distribution Functions for  mean-field quantum dynamics}

\author{Gandeeb Bhattarai} \address{Gran Sasso Science Institute – GSSI, viale Francesco Crispi, 7 - 67100 L'Aquila (AQ), Italy.} \email{gandeeb.bhattarai@gssi.it}

\begin{document}

\begin{abstract}
We consider fluctuations of bounded self-adjoint one-particle observables under the mean-field dynamics of bosonic $N$-body systems. Lemm and Rademacher \cite{otocpaper} proved that these fluctuations satisfy a (multivariate) central limit theorem (CLT). The CLT can be recast  as the pointwise-in-time convergence of the spectral cumulative distribution function (CDF)
\[
\begin{aligned}
  &\lim_{N\to\infty}\left\langle \psi_{N,t}, {\bf 1}_{(-\infty,\lambda]}\left(\frac{d\Gamma_N(A-\braket{\varphi_t,A\varphi_t})}{\sqrt{N}} \right)\psi_{N,t}\right\rangle=\left\langle \Omega, {\bf 1}_{(-\infty,\lambda]}(\Phi(f_t))\Omega \right\rangle.
\end{aligned}
\]
where $H_N$ is the mean field Hamiltonian, $\psi_{N,t}=e^{-itH_N}\varphi_0^{\otimes N}$ with $\varphi_0\in H^4(\mathbb{R}^3)$, $A$ an observable and $\Phi(f_t)=a(f_t)+a^*(f_t)$ is the Segal field operator of a function $f_t$ obtained from the nonlinear Bogoliubov dynamics. Here, we improve the pointwise-in-time spectral CDF convergence to uniform-in-time convergence for bounded times if $\lambda \neq 0$. We further generalize the argument to make this improvement for other convergence in distribution results, not only the CLT, by controlling the spectral concentration of the relevant unbounded operators uniformly in time.
\end{abstract}
\maketitle

\section{Introduction}
The law of large numbers (LLN), central limit theorem (CLT), large deviation estimates and invariance principles are standard results in probability theory, established for both independent and weakly dependent random variables. In recent years, results from probability theory have also emerged in the field of many-body quantum mechanics, particularly weakly interacting bosonic systems.\\
A system of $N$ bosons is modelled by a symmetric wave function $\psi_{N,t}\in L^2(\mathbb{R}^3)^{\otimes_{sym}{N}}$ where the dynamics is given by the Schrödinger equation
\begin{equation}
    \mathrm{i}\frac{\partial \psi_{N,t}}{\partial t}=H_{N}\psi_{N,t}.
    \label{eqn:amybodyhamileqn}
\end{equation}
In the mean field regime, where all particles interact but weakly, the Hamiltonian $H_N$ is given by the formula:
\begin{equation}
    H_N=\sum_{i=1}^N (-\Delta)_i+\frac{1}{N}\sum_{1\le i< j\le N} v(x_i-x_j)
    \label{eqn:manybodyhamil}
\end{equation}
where
\begin{equation*}
    (-\Delta)_i:=\mathbf{I}\otimes... \overbrace{-\Delta}^{i^{th} \text{component}} \otimes ... \otimes \mathbf{I},\footnote{We are omitting the N dependence on $(-\Delta)_i$ so that the notation is not too heavy.}
\end{equation*}
$\mathbf{I}$ is the identity on $L^2(\mathbb{R}^3)$ and $v:\mathbb{R}^3\to \mathbb{R}$ is a two body interaction potential to be defined later (see Assumption \ref{assumption:potential}).
The dynamics of the solution to the Schrödinger equation for the Hamiltonian in equation (\ref{eqn:manybodyhamil}) can be approximated in the large-particle limit using the solution of the Hartree equation:
\begin{equation}
    i\partial_{t}\varphi_t=-\Delta \varphi_t + \varphi_t(v*|\varphi_t|^2).
    \label{eqn:hartreeequation}
\end{equation}
Equation (\ref{eqn:hartreeequation}) is globally well-posed in $H^1(\mathbb{R}^3)$ and $\psi_{N,t}:=e^{-iH_N t}\varphi_0^{\otimes N}$ converges to $\varphi_t^{\otimes N}$ in the sense of density matrices; both facts are also proven in \cite{schleinigorrodniaski}. The convergence in sense of density matrices implies that the expectation of certain self-adjoint observables on $\psi_{N,t}$ is approximated by expectation of such observables on $\varphi_t^{\otimes N}$ so the mean field behaviour is effectively described by Hartree dynamics. This leads to law of large number (LLN) results proven using Markov's inequality (see  \cite{gbenkkirkschlein}, \cite{rademacherdependentrv}, \cite{rademacherschlein}). One can go a step further and study fluctuations around the average behaviour which has led to central limit theorem (CLT) and multivariate CLT results, first proven in \cite{gbenkkirkschlein} and \cite{buchholzsaffirioschlein} respectively. Since then, CLTs have been established for different initial states and scaling regimes in \cite{petratlea}, \cite{jacobcaracischlein}, \cite{rademacherdependentrv}, \cite{rademacherintermediateregime}, \cite{rademacherschlein}. Large deviation estimates have been established in \cite{kkirkrademacherschlein}, \cite{srademacherrseiringer} and an edgeworth expansion result has been proven in \cite{petratlea}.\\
Here, we focus on strengthening the CLT results. Dynamic (static) CLT is convergence of expectation values of characteristic functions supported on all left half lines with respect to (w.r.t) fluctuation measures to the same w.r.t normal measures for all fixed times (for an intial time). We will also refer to such convergence as 'characteristic functions supported on all left half lines expectation convergence to normal measures' which is precisely the convergence implied by equation (\ref{eqn:quantitativeuniformSCDF}) for a singleton set $B$. In literature, CLTs are proven using compactly supported smooth (CSS) functions expectation convergence to normal measures. However, such convergence is valid uniformly in time in a bounded domain. Here, we show that CSS functions expectation convergence to measures with continuous probabilty density function (PDF) uniformly in time implies characteristic function supported on bounded intervals expectation convergence to the same measures uniformly in time. Proving uniform tightness of the relevant measures, this leads to uniform-in-time CLT results like Theorem \ref{thm:uniformconvquantitative}. Moreover, a similar proof can be repeated to get an analogous result in the Gross-Pitaevskii regime using results in \cite{jacobcaracischlein}. Recently, CSS function expectation convergence to measures with densities defined by a polynomial times a Gaussian has been established in \cite{petratlea}. If such a result is generalized to dynamics (even a dynamical Edgeworth expansion is expected to hold: see \cite{petratlea} pg 8-9) uniformly in time, our techniques are applicable. Such a dynamical result is not proven yet, so we apply the concepts to limiting measures that are Gaussians emphasizing steps which can be repeated in the general setting.

The main part of our work is Section \ref{sec:keythms} where we study controlled spectral concentration (see Definition \ref{def:lowconcdefn}), which quantifies spectral mass around a point uniformly in time using which we upgrade uniform-in-time CSS function expectation convergence to uniform-in-time bounded interval characteristic function expectation convergence. We summarize the precise requirements for the upgrade, both for the CLT and more generally, at the end of Section \ref{sec:keythms} and discuss the physical significance of the uniform-in-time CLT in Remark\smartref{rem:unifconvremark}{rem:physicalresult}.

 We also made efforts to study the fluctuation operators using non commutative probability theory, particularly free\footnote{Freeness is the generalization of independence in non commutative probability theory.} probability theory. However, we prove that the fluctuation process $t \to D^{(N)}_t$ (defined in Definition \ref{eqn:heisenbergobservable}) is not a sequence of free processes unless the limiting random process is trivial in Appendix \ref{appendix:nonfreeprocess}. The non commutative framework also includes other CLT results for problems in quantum mechanics\footnote{We will call this field quantum probability theory, which we discuss more in the Appendix, to distinguish it from free probability theory.}. Using the language in this field, we reframe the multivariate CLT result from \cite{otocpaper} as an invariance principle in the Appendix \ref{sec:appendixmeasurelessIP}. This is done purely to link up the mathematical language in different fields and no originality is claimed. Now, let us recall some standard notions from many-body quantum theory.
\subsection{Preliminaries}
  We will be working on the bosonic Fock space, $\mathcal{F}:=\bigoplus_{l=0}^{\infty}L^2(\mathbb{R}^3)^{\otimes_{sym}{l}}$ and the $k^{th}$ truncated Fock space $\mathcal{F}^{\le k}:=\bigoplus_{l=0}^{l=k}L^2(\mathbb{R}^3)^{\otimes_{sym}{l}}$. For $\Psi\in \mathcal{F}$, we define the number operator on the Fock space by
\begin{equation}
\mathcal{N}\Psi:=\bigoplus_{m\ge 0}m\Psi_m
\end{equation}
which is self-adjoint on its maximal domain. Now we define the creation and annihilation operators.

\begin{definition}[Annihilation and creation operators on particle sectors]
For $f\in L^2(\mathbb{R}^3)$, we define the annihilation and creation operators
\begin{align}
    &a(f):L^2(\mathbb{R}^3)^{\otimes_{sym}{n}}\to L^2(\mathbb{R}^3)^{\otimes_{sym}({n-1})}\\
    &a^*(f):L^2(\mathbb{R}^3)^{\otimes_{sym}{n}} \to L^2(\mathbb{R}^3)^{\otimes_{sym}({n+1})}
\end{align}

\noindent explicitly for $\psi \in L^2(\mathbb{R}^3)^{\otimes_{sym}{n}} $:
\begin{align}
    &(a(f)\psi)(x_1,...,x_{n-1}):=\sqrt{n}\int dx_n \ \overline{f(x_n)} \psi(x_1,...,x_{n-1},x_n)\\
    &(a^*(f)\psi)(x_1,...,x_{n+1}):=\frac{1}{\sqrt{n+1}}\sum_{i=1}^{n+1}f(x_{i})\psi(x_1,...,\hat{x}_{i},...,x_{n+1})
\end{align}
where $\hat{x}_i$ indicates omission of the variable $x_i$. The creation and annihilation operators are extended to $\mathcal{F}^{\le k}$ and $\mathcal{F}$ by just acting on each particle sector. The domain for both operators on the Fock space is $D(\sqrt{\mathcal{N}})$. 
\end{definition}
\noindent We define the Segal field operator which describes the Gaussian fluctuation field appearing in the limiting central limit theorem.
\begin{definition}[Segal field operators]
    For $f\in L^2(\mathbb{R}^3)$, the Segal field operator 
\begin{equation}
\Phi(f):D(\sqrt{\mathcal{N}})\to \mathcal{F}
\end{equation}
is defined by
\begin{equation}
    \Phi(f):=a(f)+a^*(f).
\end{equation}
\end{definition}
\noindent The Segal field operator is essentially self-adjoint for any $f \in L^2(\mathbb{R}^3)$ on $D(\sqrt{\mathcal{N}})$. Now we can state the assumptions and introduce notation for the main objects.

\subsection{Assumptions and notation}

For the entire paper, we take the inner product to be anti-linear in the first slot and linear in the second. We will be using the following assumptions throughout the paper.
\begin{assumption}[Interaction potential]
    Let $v\in L^2(\mathbb{R}^3)+L^{\infty}(\mathbb{R}^3)$ be real valued, even, i.e. $v(x)=v(-x)$, and satisfy the operator inequality $v^2\le C(1-\Delta)$ for some $C>0$.
    \label{assumption:potential}
\end{assumption}
This assumption ensures that $H_N$ has a self-adjoint extension by Friedrichs' theorem and implies the existence of a time evolution operator using Stone's theorem. It yields propagation of regularity of the Hartree solution as mentioned in equation (\ref{eqn:propofregularity}) and also ensures that the quadratic Hamiltonian in equation (\ref{eqn:quadhamiltonian}) is the generator of a two-parameter unitary operator which is a unitary Bogoliubov transform.\footnote{Although the quadratic Hamiltonians are slightly different, the proof is almost the same as in \cite{gbenkkirkschlein}.} Moreover, the Sobolev norms of the Hartree solution are bounded in time:
\begin{equation}
    \norm{\varphi_t}_{H^{k}(\mathbb{R}^3)}\le K e^{K_2 |t|}\norm{\varphi_0}_{H^{k}(\mathbb{R}^3)}
    \label{eqn:propofregularity}
\end{equation}
where the constants $K$ and $K_2$ depend on k and the $H^1$ norm of the solution is bounded uniformly in time.
\begin{assumption}[Self-adjoint operator]
 Let $J:L^2(\mathbb{R}^3)\to L^2(\mathbb{R}^3)$ be the conjugation map defined by $f\to \overline{f}$. Let $A:L^2(\mathbb{R}^3)\to L^2(\mathbb{R}^3)$ be a bounded, self-adjoint operator satisfying $\norm{(-\Delta +1)A(-\Delta+1)^{-1}}\le C$ for some $C>0$ and $AJ=JA$.
    \label{assumption:observable}
\end{assumption}

\begin{assumption}[Initial data for Hartree solution]
    Let $\varphi_0 \in H^4(\mathbb{R}^3)$ be normalized and $\varphi_t$ the solution of the Hartree equation (\ref{eqn:hartreeequation}) with initial data $\varphi_0$. Let $B\subset \mathbb{R}$ be a non-empty bounded interval.
    \label{assumption:hartreesoln}
\end{assumption}
 All the assumptions above are required to use the CSS convergence result of \cite{otocpaper}, restated here as Theorem \ref{thm:otoclemma2.3}, and the assumption on set B is required so that the convergence stated in the theorems is uniform in time because the proof in \cite{otocpaper} provides quantitative bounds. Unless stated otherwise, we restrict the time parameter and only consider $t \in B$.\\
\\
We define the symmetrized lift of the self-adjoint operator A to $L^2(\mathbb{R}^3)^{\otimes_{sym} N}$ by
\begin{equation}
    d\Gamma_N(A):=\sum_{i=1}^N \mathbf{I}\otimes... \otimes \overbrace{A}^{i^{th} \text{component}} \otimes ... \otimes \mathbf{I}.
\end{equation}
Using the operator $A$, we define their corresponding scaled and centered operators in the Heisenberg picture up to conjugation by excitation unitaries (see Definition \ref{def:flucunitary}) as
 \begin{equation}
     D^{(N)}_t:=U_{N,0}\exp(iH_N t)\frac{d\Gamma_N(A-\braket{\varphi_t,A\varphi_t} )}{\sqrt{N}}\exp(-iH_N t) U_{N,0}^*.
     \label{eqn:heisenbergobservable}
 \end{equation}
The operator-valued random process $D^{(N)}_t$ will be the main object we study in the paper and arises as a result of studying the expectation of the scaled and centered operator of $A$ on the time evolution of some state in many-body quantum theory. This can be seen from the identity
\begin{equation*}
    \braket{\Omega,D^{(N)}_t \Omega}=\left\langle \exp(-iH_N t)\varphi_0^{\otimes N},\frac{d\Gamma_N(A-\braket{\varphi_t,A\varphi_t})}{\sqrt{N}} \exp(-iH_N t)\varphi_0^{\otimes N}\right\rangle.
\end{equation*}
Unitary conjugations commute with the functional calculus so we are essentially studying the Heisenberg time evolution of the scaled and centered operator A. In the large-particle limit, the statistics of the observables are described by the Bogoliubov dynamics.
\subsection{Bogoliubov Dynamics}
In order to state the main result, we require the notion of the so called Bogoliubov dynamics. In Section \ref{sec:fluctuationdynamics}, we point out how they naturally emerge as a limit of the fluctuation dynamics but here we describe them briefly as they determine the function which encodes the dynamics of the fluctuation in the large-particle limit.\\
We consider a two-parameter family of Bogoliubov maps given by $\Theta(t;s):L^2(\mathbb{R}^3) \oplus L^2(\mathbb{R}^3) \to L^2(\mathbb{R}^3) \oplus L^2(\mathbb{R}^3)$ of the form:
\begin{equation}
    \Theta(t;s)=\begin{pmatrix}
        U(t;s)& JV(t;s)J\\
        V(t;s) & JU(t;s)J
    \end{pmatrix}    
    \label{eqn:Bogoliubovmapsexpform}
\end{equation}
where $U(t;s): L^2(\mathbb{R}^3) \to L^2(\mathbb{R}^3)$ and $V(t;s): L^2(\mathbb{R}^3) \to L^2(\mathbb{R}^3)$ are bounded linear maps that follow the relations
\begin{equation}
    \Theta^*(t;s) S \Theta(t;s) =\Theta(t;s) S \Theta^*(t;s)=S
    \hspace{0.3cm} \text{where} \hspace{0.3cm} S:=\begin{pmatrix}
      1 &0\\
      0 & -1
    \end{pmatrix}.
\end{equation}
Now, we introduce some notation to define the PDE governing the two-parameter family
\begin{align*}
        &q_t:=\mathbf{I}-\ket{\varphi_t}\bra{\varphi_t} \hspace{3.3cm} h_{\varphi_t}:=-\Delta +v*|\varphi_t|^2\\
      &K_{1,t}(x,y):=v(x-y)\varphi_t(x)\overline{\varphi_t(y)} \hspace{0.7cm} K_{2,t}(x,y):=v(x-y)\varphi_t(x)\varphi_t(y)\\
      &\tilde{K}_{1,t}:=q_t K_{1,t}q_t \hspace{3.7 cm} \tilde{K}_{2,t}:=q_tK_{2,t}Jq_tJ.
\end{align*}
The Bogoliubov maps satisfy the PDE
\begin{equation}
        \mathrm{i}\frac{d}{dt}\Theta(t;s)= \Theta(t;s) \mathcal{S}_t
\end{equation}
    where 
    \begin{equation*}
    \mathcal{S}_t:=
        \begin{pmatrix}
            -h_{\varphi_t}-\tilde{K}_{1,t} & \tilde{K}_{2,t}\\
            -J\tilde{K}_{2,t}J & J(h_{\varphi_t}+\tilde{K}_{1,t})J
        \end{pmatrix}
        \hspace{0.3cm} \text{and} \hspace{0.3cm} \Theta(t;t)=\begin{pmatrix}
            1 & 0\\
            0 & 1
        \end{pmatrix}.
    \end{equation*}
Moreover, $\Theta(t;s)$ fulfills the equation $\Theta(t;s)(\varphi_t,J\varphi_t)=(\varphi_s,J \varphi_s)$. Using this relation, we define the solution operator $\mathcal{L}(t;s):=U(t;s)+JV(t;s)$ which fulfills $\mathcal{L}(t;s)\varphi_t=\varphi_s$.\footnote{See Section \ref{sec:manybodyquantumtheory} for more references of proofs of these identities.} For $A$ satisfying Assumption \ref{assumption:observable}, we define the function

\begin{equation}
f_{t}:=\mathcal{L}(t;0)q_tA\varphi_t
\end{equation}
which describes the limit of the fluctuations.

\subsection{Restatement of uniform CSS convergence to normal measures (Theorem 2.3) from \cite{otocpaper}}
A multivariate result was proven in \cite{otocpaper}; however we only require the univariate convergence result which we formulate slightly differently. In order to reduce the number of expressions we will refer to $\ket{\Omega}$ as the vacuum of both truncated Fock spaces and the Fock space (where vacuum is the vector with 1 on the 0th component and 0 on the rest). 

\begin{theorem}[Uniform CSS convergence result]
\label{thm:otoclemma2.3}
   Let $v, A, \varphi_t$ satisfy Assumptions \ref{assumption:potential}, \ref{assumption:observable} and \ref{assumption:hartreesoln} respectively. Let $D^{(N)}_t$ be as in equation (\ref{eqn:heisenbergobservable}). Let $t\in \mathbb{R}$ and $g\in L^1(\mathbb{R})$ satisfy $(1+|k|^2)^{\frac{5}{2}}\hat{g}(k) \in L^1(\mathbb{R})$. Then there exist $P_1,K_2>0$ such that
   \begin{equation}
       \left|\braket{\Omega, g(D^{(N)}_{t})\Omega}-\braket{\Omega, g(\Phi(f_{t}))\Omega}\right| \le P_1 N^{-\frac{1}{2}} \norm{g}_{Fn} e^{e^{K_2|t|}} 
       \label{eqn:otocthm2.3}
   \end{equation}
 where $\norm{g}_{Fn}:=\int dk \ (1+|k|^2)^{\frac{5}{2}} |\hat{g}(k)|$. So, the convergence is uniform if $t \in B$.\footnote{The estimate can be deduced from equations (5.16), (5.35) and (5.45) in \cite{otocpaper}. In \cite{otocpaper}, there is a slight typo where the double exponential is missing in equation (5.35) which can be noticed from equation (5.34).} 
\end{theorem}
 Let us state some corollaries of the above theorem which we prove in the Appendix \ref{appendix:corofsmoothmixedmomentthm}.
 
\begin{corollary}[Qualitative behaviour of the spectral measures]
\label{rem:corofsmoothmixedmoment}
\leavevmode
    \begin{itemize}

    \item[(i)] Let A satisfy Assumption \ref{assumption:observable}. Fix $t\in B$. If $\varphi_t$ is not an eigenvector of A, the mass of the spectral measure $\mu_{D^{(N)}_t}$ disperses all over $\mathbb{R}$. This means that $\alpha_p:=\cup_{N\ge p}\sigma(D^{(N)}_t)$ is dense in $\mathbb{R}$ for any $p \in \mathbb{N}$.
    \vspace{0.3cm}
    \item[(ii)] Let A satisfy Assumption \ref{assumption:observable}. Fix $t\in B$. If $\varphi_t$ is an eigenvector of A, the mass of the spectral measure $\mu_{D^{(N)}_t}$ concentrates towards 0 as $N\to \infty$. This means that for every $\delta>0$, $\mu_{D^{(N)}_t}((-\delta,\delta)^c)\to 0$ as $N\to \infty$.
   \end{itemize}
\end{corollary}
 
 We formulate the multivariate CLT (Theorem 2.3 from \cite{otocpaper}) as an invariance principle in the sense of \cite{accardiipnotbook}, \cite{bookonFCLT} in the Appendix \ref{sec:appendixmeasurelessIP}.


\subsection{Spectral cumulative distribution functions}
\label{subsec:MeasurebasedCLTandIP}
In order to formulate characteristic functions on left half lines expectation convergence to suitable measures statements precisely, we define the distributions of the non-commutative random variables $D^{(N)}_t$ using spectral theorem as the measure that satisfies
\begin{equation}
 \braket{\Omega,f(D^{(N)}_t)\Omega}=\int f d\mu_{D^{(N)}_t}=:\mu_{D^{(N)}_t}(f).
 \label{eqn:spectralmeasuredefn}
 \end{equation}
 Similarly, we get the distributions for the Segal field operators
 \begin{equation}
 \braket{\Omega,g(\Phi(f_t))\Omega}=\int g d\mu_{\Phi(f_t)}=:\mu_{\Phi(f_t)}(g).
 \end{equation}
\begin{remark}
    Let $\norm{f_t}\neq 0$. Using Wick's theorem, we have $\mu_{\Phi(f_t)}(x^{2k})=\norm{f_{t}}^{2k}\frac{(2k)!}{2^k k!}$ which are exactly the moments of a Gaussian centered at 0 with standard deviation $\norm{f_t}$. Using Carleman's condition from \cite{mfleermanwkirsch} Theorem (3.3 a)), we get that $\mu_{\Phi(f_t)}$ is a normal distribution centered at 0 with standard deviation $\norm{f_t}$.
    \label{rem:specmeasgaussian}
\end{remark}
 
Next, we define the spectral cumulative distribution functions of the self-adjoint operators.
\begin{definition}[Spectral cumulative distribution function (spectral CDF)]
We define the spectral CDF of $ D_t^{(N)}$ as $ F_t^{(N)}(\lambda):=\braket{\Omega,{\bf 1}_{(-\infty,\lambda]}(D_t^{(N)})\Omega}$ where ${\bf 1}_{(-\infty,\lambda]}(D_t^{(N)})$ is defined using the functional calculus of $ D_t^{(N)}$ which is self-adjoint. Analogously, $F_t(\lambda):=\braket{\Omega,{\bf 1}_{(-\infty,\lambda]}(\Phi(f_t))\Omega}$.
\label{def:CDFdefinition}
\end{definition}
Using Born's rule, $F^{(N)}_t(\lambda)$ gives the probability that the (scaled and centered) outcome of the experiment corresponding to the observable A on the time evolution of the condensate state $\varphi_0^{\otimes N}$ is between $-\infty$ and $\lambda$. Notice that the characteristic functions on left half lines expectation convergence to Gaussians is exactly convergence of the spectral CDFs $F^{(N)}_t$ to $F_t$.
\subsection{Structure of the paper}
In Section \ref{sec:mainresultsection}, we state our quantitative spectral CDF uniform convergence result and introduce objects to generalize the uniform convergence result. In Section \ref{sec:manybodyquantumtheory}, we recall fluctuation dynamics from many-body quantum theory. In Section \ref{sec:lowconcsection}, we prove that the set where uniform convergence of spectral CDFs holds is $\mathbb{R}$ or $\mathbb{R} \setminus \{0\}$. In Section \ref{sec:unifomCDF}, we give the quantitative and non-quantitative proofs of uniform convergence of spectral CDFs.\\
In the Appendix \ref{sec:NC probability theorylanguage}, we recall non-commutative probability theory. In \ref{appendix:nonfreeprocess}, we prove that the sequence of non-commutative random process $D^{(N)}_t$ is not free unless $\Phi(f_t)$ is trivial. We discuss CLT and invariance principle results that have been obtained in free and quantum probability theory in \ref{sec:appendixmeasurelessIP}. We prove some standard lemmas used in remarks and proofs in \ref{appendix:mollifier} and \ref{appendix:continuity}. In \ref{appendix:corofsmoothmixedmomentthm}, we prove some corollaries of the CLT result.

\section{Main results}
\label{sec:mainresultsection}
\subsection{Upgrade from uniform CLT to uniform convergence of spectral CDFs}
We upgrade the uniform CLT result into a uniform convergence of spectral CDFs away from 0 and defer the discussion of differences from \cite{buchholzsaffirioschlein} to the remarks.
\begin{theorem}[Quantitative uniform convergence of spectral CDFs]
    Let $v, A, \varphi_t$ satisfy Assumptions \ref{assumption:potential}, \ref{assumption:observable} and \ref{assumption:hartreesoln} respectively. Let $D^{(N)}_t$ and $F^{(N)}_t$ be as in equation (\ref{eqn:heisenbergobservable}) and Definition \ref{def:CDFdefinition} respectively. Let $\lambda \in \mathbb{R} \setminus \{0\}$ and B a bounded interval. Then, there exists $N(\lambda)$ such that for all $N\ge N(\lambda)$, the following quantitative estimate holds:
    \begin{equation}
         \sup_{t\in B}|F^{(N)}_t(\lambda)-F_t(\lambda)|=\sup_{t\in B}|(\mu_{D^{(N)}_t}-\mu_{\Phi(f_t)})({\bf 1}_{(-\infty,\lambda]})| \le \widetilde{C}(M_{\lambda},\xi) N^{-\frac{1}{17}}
         \label{eqn:quantitativeuniformSCDF}
    \end{equation}
    where $M_{\lambda}>0$ is a constant which satisfies $M_{\lambda}^2\ge \frac{2}{\pi exp(1) \lambda^2}$ and $\xi$ depends on the bounded set $B$ and constants appearing in Theorem \ref{thm:otoclemma2.3}, which depend on $v$, $A$ and $\varphi_0$.\footnote{See proof for the explicit form of $\widetilde{C}$.}
\label{thm:uniformconvquantitative}
\end{theorem}
\noindent We give the proof in Section \ref{subsec:quantitativepathwise}.

\begin{remark}
\label{rem:unifconvremark}
\begin{enumerate}[]
    \item The statement in Corollary 1.2 from \cite{buchholzsaffirioschlein} is made for a fixed time where the limiting Gaussian is non-degenerate. For a uniform-in-time convergence result, blowup of Gaussians at 0 when their variance goes to 0 needs to be taken into account. This is why the uniform estimate is lost at 0 and also why it is excluded in our result. If $\norm{f_t}>M>0$ for all $t \in B$ then a slight modification of the proof also yields a similar quantitative estimate of uniform convergence of spectral CDFs on $\lambda=0$.
    \label{rem:whenholdsalsofor0}
    \item The same methods used in the proof are applicable to upgrade the uniform CLTs in \cite{jacobcaracischlein}, \cite{rademacherdependentrv} to a uniform convergence of spectral CDFs in the corresponding settings.
    \item The physical interpretation of the above theorem is similar to the discussion in Section \ref{subsec:MeasurebasedCLTandIP}. By Born's rule, for $\lambda\neq 0$, our result allows us to approximate the probability that the (scaled and centered) outcome of the experiment corresponding to the observable A on the time evolution of the condensate state $\varphi_0^{\otimes N}$ (in the large-particle limit) lies between $-\infty$ and $\lambda$ using CDFs of Gaussians evaluated at $\lambda$ with variance $\norm{f_t}^2$ (i.e $F_t(\lambda)$) uniformly for t in a bounded set B.\footnote{In the general case, we get $\lambda\in \mathbb{R} \setminus \{0\}$. See Lemma \ref{thm:lowconc} for when $\lambda\in \mathbb{R}$.} So, the fluctuation around the mean field evolution can be described using Bogoliubov dynamics and the solution to Hartree's equation uniformly in time.
    \label{rem:physicalresult}
    
\end{enumerate}
\end{remark}

\subsection{Key ideas for general limiting measures}
\label{sec:keythms}
In this section we identify and define the key probabilistic concept, which we call controlled spectral concentration, that quantifies the absence of spectral mass near a point and is used to upgrade the convergence of
expectation values of smooth functions to that of characteristic functions. We break down the non quantitative proof of uniform convergence of spectral CDFs so that the proof can be repeated in more general settings including: more general limiting distributions and if only a non-quantitative version\footnote{Uniform convergence in time is required but the proof can be non-quantitative in number of particles.} of Theorem \ref{thm:otoclemma2.3} from \cite{otocpaper} is known. Now, we define controlled spectral concentration using notation defined in equation ($\ref{eqn:spectralmeasuredefn}$).
\begin{definition}[Controlled spectral concentration (CSC)]
    \label{def:lowconcdefn}
    We say that a family of Borel measures $\mu_t$ has controlled spectral concentration (CSC) at $\lambda$ on the right if $\forall \epsilon>0$, $\exists \delta>0$ such that $\mu_t((\lambda,\lambda+\delta))<\epsilon$ for all $t\in B$. An analogous statement can be made for CSC from the left.\\
    We say the sequence of families of measures $\mu_{D^{(N)}_t}$ eventually has controlled spectral concentration at $\lambda$ on the right if: $\forall \epsilon>0$ $  \exists \delta_{\epsilon}>0$ and $\overline{N}_{\epsilon}\in \mathbb{N} \text{ such that } \forall p\ge\overline{N_{\epsilon}}$, we have $\mu_{D^{(p)}_t}((\lambda,\lambda+\delta_{\epsilon}))<\epsilon$ for all $t \in B$.
\end{definition}
\noindent 
We define the set with no degeneracy $B_{\neq 0}:=\{t\in B: \norm{f_t}\neq 0\}$\footnote{This is to exclude the case of $\mu_{\Phi(0)}$ which is a pure point measure.} and using CSC define two important sets: 
\begin{align}
    &\Gamma:=\{\lambda\in \mathbb{R}:\mu_{D^{(N)}_t} \text{ eventually has CSC at $\lambda$ on the right for all $t\in B_{\neq 0}$}\},
    \label{eqndefn:gamma}\\
    &\widetilde{\Gamma}:=\{\lambda \in \mathbb{R}: \mu_{\Phi(f_t)}\text{ has CSC at $\lambda$ on the left and right for all $t \in B_{\neq 0}$}\}
    \label{eqndefn:gamma2}
\end{align}
and prove that uniform convergence of spectral CDFs holds on $\Gamma \cap \widetilde{\Gamma}$. We will refer to $\Gamma$ and $\widetilde{\Gamma}$ as the eventual CSC and CSC set of $\{\mu_{D^{(N)}_t}\}$ and $\{\mu_{\Phi(f_t)}\}$ over $B_{\neq 0}$ respectively. We also prove that $\Gamma \cap \widetilde{\Gamma}$ equals $\mathbb{R}$ or $\mathbb{R} \setminus \{0\}$ in Lemma \ref{thm:lowconc}. Let us now state the non-quantitative uniform convergence result.
\begin{theorem}[Uniform convergence of spectral CDFs (non-quantitative)]
    Let $\Gamma$, $\widetilde{\Gamma}$ be defined as in equations (\ref{eqndefn:gamma}) and (\ref{eqndefn:gamma2}) respectively and $\lambda \in \Gamma \cap \widetilde{\Gamma}$. Then, we get
    \begin{equation}
        \lim_{N\to \infty}\sup_{t\in B_{\neq 0}}|F^{(N)}_t(\lambda)-F_t(\lambda)|=\lim_{N\to \infty}\sup_{t\in B_{\neq 0}}|\mu_{ D_t^{(N)}}({\bf 1}_{x\le \lambda})-\mu_{\Phi(f_t)}({\bf 1}_{x\le \lambda})|=0.
    \end{equation}
    
We give the proof in Section \ref{sec:nonqntproof}.
    \label{thm:uniformconv}
\end{theorem}
\noindent \textit{Idea of the proof}\\
The following is the idea of the proof. In order to bound $\sup_{t\in B_{\neq 0}}|\mu_{ D_t^{(p)}}({\bf 1}_{x\le \lambda})-\mu_{\Phi(f_t)}({\bf 1}_{x\le \lambda})|$, we restrict to a compact set by proving uniform tightness using Bose-Einstein condensation for the fluctuation measures and Chevychev's inequality for the Gaussians whose variance is bounded for bounded times. Then, we use smooth bump functions from Lemma \ref{lemma:mollifierapproximation} to approximate the characteristic function on the compact interval and control the error coming from the over-approximation using uniform tightness and CSC at $\lambda$ on the right and conclude using the CLT result.
\begin{remark}
    The above theorem holds on $B_{\neq 0}$ but Theorem \ref{thm:uniformconvquantitative} holds on all of $B$. This is because $\mu_{\Phi(0)}$ is a pure point measure which needs to be dealt with separately. We discuss this in more detail in Remarks \smartref{rem:lowconcremarks}{rem:generalimprovement} and \smartref{rem:lowconcremarks}{rem:degencase}.
\end{remark}
\noindent In order to make Theorem \ref{thm:uniformconv} effective, we identify $\Gamma \cap \widetilde{\Gamma}$. This is the content of the next lemma which is proved in Section \ref{sec:lowconcsection}.
\begin{lemma}[Relations between $\Gamma$ and $\widetilde{\Gamma}$]
 Let $\Gamma$, $\widetilde{\Gamma}$ be defined as in equations (\ref{eqndefn:gamma}) and (\ref{eqndefn:gamma2}) respectively. We get $\widetilde{\Gamma}\subset \Gamma.$
\leavevmode
    \begin{itemize}
    \item[(i)] If $\norm{f_t}>C$ for some $C>0$ for all $t\in B$ then $\Gamma=\mathbb{R}=\widetilde{\Gamma}$. 
    \label{thm:lowconc}
    \vspace{0.3cm}
    \item[(ii)] If there exists a sequence $ t_i \in B$ such that $0< \norm{f_{t_i}}\to 0$, then $\mathbb{R} \setminus \{0\} \subset \Gamma$ and $\widetilde{\Gamma}=\mathbb{R} \setminus \{0\}$.
   \label{thm:lowconc2}
   \end{itemize}
\end{lemma}
\begin{remark}
\label{rem:lowconcremarks}
\begin{enumerate}[]
    \item Consider a sequence of non-commutative random processes $R^{(N)}_t$ and $R_t$, where the distributions are defined as for $D^{(N)}_t$ and $\Phi(f_t)$, which 
satisfy a uniform-in-time CSS function expectation convergence to $\{\mu_{R_t}\}_{t \in B}$ where $\{\mu_{R_t}\}$ have a continuous density with respect to the Lebesgue measure. Using the same steps of the proof of the above lemma in Section \ref{sec:lowconcsection}, the eventual CSC set over $B$ for the process $R^{(N)}_t$ contains the CSC set over $B$ of the process $R_t$. 
    \label{rem:generalimprovement}
    \item We specifically discuss the expected generalization of the result in \cite{petratlea}. If the fluctuations around time evolution of low-lying excited states also satisfy a uniform-in-time CSS function expectation convergence to measures with density given by a polynomial times a Gaussian, then the same techniques would be applicable to establish controlled spectral concentration. One would need to treat zero variance case separately as we do here.
    \label{rem:Hermitegen}
    \item The assumptions of Lemma \ref{thm:lowconc} do not cover all the cases. Using Lemma \ref{lem:f_tcont}, we get $t\to \norm{f_t}$ is continuous so the only remaining case is if $\norm{f_t}=0$\footnote{A Gaussian with 0 variance is considered to be the delta probability measure concentrated at 0.} for all $t\in B$. In this case, the CSC set over $B$ of $\mu_{\Phi(f_t)}$ is $\mathbb{R}$ and eventual CSC set over $B$ of $\mu_{D^{(N)}_t}$ contains $\mathbb{R}\setminus \{0\}$ using similar ideas as the proof of the above lemma in Section \ref{sec:lowconcsection}. One cannot use Remark \smartref{rem:lowconcremarks}{rem:generalimprovement} in this case as the limiting measure is pure point.
    \label{rem:degencase}
    \item We also provide a criterion for when the assumption for part i) of Lemma \ref{thm:lowconc} is satisfied in Remark \ref{rem:criteriaforlowconc1}.
\end{enumerate}
\end{remark}
\noindent 

\vspace{0.1cm}
\noindent \emph{Main challenges and summary for the upgrade}\\
In order to upgrade uniform-in-time CSS function expectation convergence to uniform-in-time characteristic function on bounded interval expectation convergence, one needs to control the spectral mass of the tail of the sequence of measures and the limiting measures uniformly in time. \\
\label{summaryforupgrade}
One can upgrade uniform CSS convergence results like Theorem \ref{thm:otoclemma2.3} to an analogous result as Theorem \ref{thm:uniformconvquantitative}, uniform convergence of spectral CDFs, by proving uniform tightness of the fluctuation measures and the Gaussians. See Remark \smartref{rem:unifconvremark}{rem:whenholdsalsofor0} for when the result would also hold for $\lambda=0$.\\
Suppose $\mu_{R_t}$ and $\mu_{R^{(N)}_t}$ are a sequence of families of measures corresponding to the self-adjoint operators $R_t$ and $R^{(N)}_t$ which satisfy a uniform-in-time CSS function expectation convergence to $\mu_{R_t}$. If $\mu_{R_t}$ has a continuous density with respect to the Lebesgue measure, the eventual CSC set for the process $R^{(N)}_t$ contains the CSC set of the process $R_t$ by Remark \smartref{rem:lowconcremarks}{rem:generalimprovement}. In addition if $\mu_{R^{(N)}_t}$ are eventually uniformly tight and $\mu_{R_t}$ are uniformly tight, one gets uniform convergence of spectral CDFs of $R^{(N)}_t$ to spectral CDFs of $R_t$ on the CSC set of $R_t$.
\section{Standard tools from many-body quantum theory}
\label{sec:manybodyquantumtheory}
We collect some properties of the creation and annihilation operators. For $f,g\in L^2(\mathbb{R}^3)$, the creation and annihilation operators on $\mathcal{F}$ satisfy the canonical commutation relations (CCR) on $D(\mathcal{N})$:
 \begin{align}
     &[a(f),a^*(g)]=\braket{f,g}\mathbf{I}\\
     &[a(f),a(g)]=0=[a^*(f),a^*(g)]
 \end{align}

\noindent We define an operator using the creation and annihilation operators.

\begin{definition}[Generalized annihilation operator]
\label{defn:Segalgenerazlied}
For $f,g\in L^2(\mathbb{R}^3)$, the generalized annihilation operator is the map 
\begin{equation}
A(f,g):D(\sqrt{\mathcal{N}})\to \mathcal{F}
\end{equation}
defined by:
\begin{equation}
    A(f,g):=a(f)+a^*(\overline{g}).
\end{equation}
\end{definition}
\subsection{Fluctuation dynamics}
\label{sec:fluctuationdynamics}
We define some special unitary operators, introduced in \cite{lewinsefartynamsolovej}, on the truncated Fock space to study the dynamics of fluctuations around suitable initial states. In \cite{otocpaper}, they were used to study fluctuations around sufficiently regular initially factorized states and define fluctuation operators that turn into unitary Bogoliubov transforms in the large-particle limit.
\begin{definition}
\label{def:flucunitary}
Let $\beta_{N,t} \in L^2(\mathbb{R}^3)^{\otimes_{sym} N}$ where $\otimes_{sym}$ is the symmetrized tensor product. Then $\beta_{N,t}$ can be uniquely decomposed as
\begin{equation}
\beta_{N,t}=\eta_{N}+\eta_{N-1}\otimes_s\varphi_t+\cdots+\eta_{0}\varphi_t^{\otimes N}
\end{equation}
where $\otimes_s$ is the symmetrizing tensor product between two vectors\footnote{See \cite{lewinsefartynamsolovej} for normalization constants.} and $\eta_{i}\in (\{\varphi_t\}^{\perp})^{\otimes_{sym}i}$.
We define the operator $U_{N,t}: L^2(\mathbb{R}^3)^{\otimes_{sym} N}\to \bigoplus_{i=0}^N (\{\varphi_t\}^{\perp})^{\otimes_{sym}i}$ by
 \begin{equation}
     U_{N,t}\beta_{N,t}:=\eta_{0}\oplus \eta_{1} \oplus .... \oplus \eta_{N}.
 \end{equation}
\end{definition}
  Since $\varphi_t$ is normalized, $U_{N,t}$ is a unitary operator. Hence its inverse is its adjoint which satisfies $U_{N,t}^* ((1,0,...,0))=\varphi_{t}^{\otimes N}$. We collect some properties from \cite{schleinnamlewin}.
  \begin{align}
      &U_{N,t}a^*(f)a(g)U_{N,t}^*=a^*(f)a(g)\\
      &U_{N,t}a^*(\varphi_t)a(\varphi_t)U_{N,t}^*=N-\mathcal{N}_{+}(t)\\
      &U_{N,t}a^*(f)a(\varphi_t)U_{N,t}^*=a^*(f)\sqrt{N-\mathcal{N}_+(t)}\\
      &U_{N,t}a^*(\varphi_t)a(f)U_{N,t}^*=\sqrt{N-\mathcal{N}_+(t)}a(f)
  \end{align}
where $f,g \in \{\varphi_t\}^{\perp}$, $\mathcal{N}_+(t):=\mathcal{N}-a^*(\varphi_t)a(\varphi_t)$ and $\mathcal{N}$ is the number operator on the truncated Fock space. We then define the unitary operator used in \cite{otocpaper} to describe the fluctuation around the Hartree solution
  \begin{equation}
  W_N (t;0):=U_{N,t}exp(-iH_Nt)U_{N,0}^*.
  \end{equation}
  The time derivative of $W_N(t;0)$ can be calculated to get
  \begin{equation}
      i\partial_t W_N(t;0)=\mathcal{G}_N(t) W_N(t;0).
  \end{equation}
See \cite{otocpaper}  for the explicit form of $\mathcal{G}_N(t)$. Explicit computation to get the formula for $\mathcal{G}_N(t)$ can be found in \cite{schleinnamlewin}.
 As $N\to \infty$, the operator $\mathcal{G}_N(t)$ converges to the operator $\mathbb{H}(t)$ in the strong sense\footnote{Note that the Hamiltonian in equation (\ref{eqn:quadhamiltonian}) is slightly different from the Hamiltonian in \cite{otocpaper} where the $Jq_tJ$ is on the right side of $K_{2,t}$ rather than on the left. This was a typo in \cite{otocpaper} which doesn't change the main results of the paper.} given by
\begin{align}
    \label{eqn:quadhamiltonian}
    \begin{split}
      \mathbb{H}(t)&=\int dx \nabla a_x^* \nabla a_x +\int dx (v*|\varphi_t|^2)(x) a_x^* a_x+ \int dx \  dy \ (\tilde{K}_{1,t})(x,y) a_x^* a_y \\
      &+\frac{1}{2}\left(\int \int dx \, dy (\tilde{K}_{2,t})(x,y) a_x^* a_y^*+\int \int dx \, dy \overline{(\tilde{K}_{2,t})(x,y)} a_x a_y\right).
    \end{split}
  \end{align}

Since the Hamiltonian $\mathbb{H}(t)$ is quadratic in a and $a^*$, the limiting dynamics is implemented by a two-parameter unitary Bogoliubov transform $\mathcal{U}_{\infty}(t;s): \mathcal{F} \to \mathcal{F}$ (see \cite{gbenkkirkschlein} which considers slightly different quadratic Hamiltonian but the same proof applies with minor modifications) and we get the equation:
 \begin{equation}
     i\partial_t \mathcal{U}_{\infty}(t;s)=\mathbb{H}(t)\mathcal{U}_{\infty}(t;s)
 \end{equation}
with the corresponding family of Bogoliubov maps which satisfy
 \begin{align}
    A(\Theta(t;s)(f_1,f_2))=\mathcal{U}_{\infty}^*(t;s)A(f_1,f_2)\mathcal{U}_{\infty}(t;s)
    \label{eqn:CCRBogmap}
    \end{align}
for $f_1,f_2 \in L^2(\mathbb{R}^3)$.

\section{Proof of controlled spectral concentration}
\label{sec:lowconcsection}
In this section, we prove all the statements in Lemma \ref{thm:lowconc}. First, let us prove the main statement $\widetilde{\Gamma}\subset \Gamma$.
\begin{proof}[Proof of main statement of Lemma \ref{thm:lowconc}]
    We prove by contradiction. Suppose for some $\lambda\in \widetilde{\Gamma}$, $\{D^{(N)}_t\}$ does not eventually have controlled spectral concentration at $\lambda$ on the right. Then $\exists \epsilon>0$ such that $\forall \overline{N}\in \mathbb{N}$ and $\forall \delta>0$, $\exists p_{\delta, \overline{N}}\ge \overline{N}$ such that $\mu_{D^{p_{\delta,\overline{N}}}_{\overline{t}}} ((\lambda,\lambda+\delta))>\epsilon$ for some $\overline{t}\in B_{\neq 0}$. Note that $\overline{t}$ also depends on $\overline{N}$ and $\delta$ but we omit this.\\
    Since $\lambda \in \widetilde{\Gamma}$ and density of $\mu_{\Phi(f_t)}$ are Gaussians other than when $f_t=0$,
    \begin{equation*}
        \mu_{\Phi(f_t)}(\lambda-\delta,\lambda)+\mu_{\Phi(f_t)}(\lambda,\lambda+\delta)=\int_{\lambda-\delta}^{\lambda+\delta}\mu_{\Phi(f_t)} < \frac{\epsilon}{2}.
    \end{equation*}
    Then, using Lemma \ref{lemma:mollifierapproximation}, we construct $g\in C_{c}^{\infty}(J)$ where $J:=(\lambda-\frac{\delta}{2},\lambda+\delta)$ such that
    \begin{equation}
        g|_{\left(\lambda,\lambda+\frac{\delta}{2}\right)}=1 \hspace{0.5cm} 0\le g\le 1
    \end{equation}
    and then extend g to $\mathbb{R}$ such that it is 0 outside J and denote this new function by g again. Notice that 
    \begin{equation}
        \int g d\mu_{\Phi(f_t)}\le\int_{\lambda-\delta}^{\lambda+\delta}d\mu_{\Phi(f_t)}\le \frac{\epsilon}{2}
        \label{eqn:lowconcoflimit1}
    \end{equation} 
    for all $t\in B_{\neq 0}$. Since g satisfies the assumptions of the CLT, $\int g d\mu_{D^{(N)}_t}\to \int g d\mu_{\Phi(f_t)}$ uniformly in $t$ so $\int g d\mu_{D^{(N)}_t}<\frac{11\epsilon}{12}$ for all sufficiently large N for all $t \in B_{\neq 0}$ but this is a contradiction to
    \begin{equation}
        \int g d\mu_{D^{p_{\delta,\overline{N}}}_{\overline{t}}} \ge \mu_{D^{p_{\delta,\overline{N}}}_{\overline{t}}} \left(\lambda,\lambda+\frac{\delta}{2}\right)> \epsilon
    \end{equation}
    since $\overline{N}>N$ can be chosen which gives $\frac{11\epsilon}{12}> \epsilon$. So, $\lambda \in \Gamma$.    
\end{proof}

\label{subsec:thmlowconci}
Now, we prove the first statement from Lemma \ref{thm:lowconc} where the assumption gives a lower bound on the variance of the Gaussians.
\begin{proof}[Proof of part i) of Lemma \ref{thm:lowconc}]
\leavevmode \\\\
    Let $\lambda\in \mathbb{R}$. By Remark \ref{rem:specmeasgaussian} we know that the measures $\mu_{\Phi({f_t})}$ are Gaussians centered at 0 with standard deviation $\norm{f_t}$ so their densities are uniformly bounded by $D:=\frac{1}{\sqrt{2\pi} C}$ by the assumption of the lemma. Let $\delta:=\frac{\epsilon}{D}$ such that $\int_{\lambda}^{\lambda+\delta}d\mu_{\Phi(f_t)}\le D \delta=\epsilon$ for all $t\in B$. The same can be done for $\int_{\lambda-\delta}^{\lambda} d\mu_{\Phi(f_t)}$ so $\lambda \in \widetilde{\Gamma}$. By $\widetilde{\Gamma} \subset \Gamma$, the proof is complete.
\end{proof}

\begin{remark}
     We prove the continuity of $t \to \norm{f_t}$ in the Appendix \ref{appendix:continuity}. If $\varphi_t$ is not an eigenvector of A for any $t\in B$ then by the key fact in the beginning of Section \ref{rem:eigenvectorSolovej}, we get $f_t\neq 0$ for any $t \in B$. So, for all compact $K\subset B$, we get that $\norm{f_t}>C(K)$ for all $t\in K$ with $C(K)>0$ since continuous functions on compact sets attain their minima. This gives a criterion for the first part of Lemma \ref{thm:lowconc}.
     \label{rem:criteriaforlowconc1}
\end{remark}
  
\label{subsec:thmlowconcii}
In the proof for Part i) of Lemma \ref{thm:lowconc}, we bounded the Gaussians uniformly only using the coefficient of the normal distribution but if we use the exponential term, we get a bound without the assumption on $\norm{f_t}$. In the case of Hermite polynomials as discussed in Remark \smartref{rem:lowconcremarks}{rem:Hermitegen}, this is more difficult since more than a Gaussian exponential needs to be controlled.
\begin{lemma}
    Let $M>0$, $\sigma>0$ and $N(.,\sigma)$ be the normal distribution centered at 0 with $\sigma$ as its standard deviation. Then $N(x,\sigma)\le M$ iff $-x^2\le 2\sigma^{2}Ln(\sqrt{2\pi}M\sigma)$. Moreover, if $x^2\ge \frac{1}{2\pi M^2 exp(1)}$ then $N(x,\sigma)\le M$ for all $\sigma>0$.
\end{lemma}
\begin{proof}
The first claim is a direct computation.
\begin{equation}
    -x^2\le 2\sigma^{2}Ln(\sqrt{2\pi}M\sigma) \iff -\frac{x^2}{2\sigma^2}\le Ln(\sqrt{2\pi} M \sigma)\iff N(x,\sigma)\le M
\end{equation}
For the second claim, we compute the minima of $h(\sigma):=2\sigma^2 Ln(\sqrt{2\pi}M\sigma)$ and use the first claim.
\begin{equation}
    0=\frac{dh}{d\sigma}=4\sigma_{min} Ln(\sqrt{2\pi}M\sigma_{min})+2\sigma_{min} 
\end{equation}    
So we have
\begin{equation}
    \sigma_{min}=\frac{exp(-\frac{1}{2})}{\sqrt{2\pi}M} \ , \ 0 \  .
\end{equation}
Since $\lim_{\sigma\to 0}h(\sigma)=0$, $\lim_{\sigma\to \infty}h(\sigma)\to \infty$ and $h(\sigma_{min})=-\frac{1}{2\pi M^2 exp(1)}$, we get that $\sigma_{min}$ is the global minimum. So $-x^2\le h(\sigma_{min})\le h(\sigma)$ for all $\sigma>0$ so $N(x,\sigma)\le M$ for all $\sigma>0$ by the first claim.
\end{proof}
\begin{remark}
    Note also that if $|x|>|\tilde{x}|>0$ and $\tilde{x}^2\ge \frac{1}{2\pi M^2 exp(1)}$ then $N(x,\sigma)\le M$ for all $\sigma>0$ as $x^2\ge \tilde{x}^2$. 
    \label{rem:gaussianbound}
\end{remark}
The idea now is to take for a fixed $\lambda \neq 0$, some M big enough so that a uniform bound can be established in an interval $(\lambda-\delta,\lambda+\delta)$ using above remark.

\begin{proof}[Proof of part ii) of Lemma \ref{thm:lowconc2}]
\leavevmode \\\\
Let $\lambda\neq 0$. We consider the case for $t \in B_{\neq 0}$ such that $\norm{f_t}\neq 0$.
Pick $\tilde{\lambda}$ such that $|\lambda|>|\tilde{\lambda}|>0$ and pick $M$ such that $\tilde{\lambda}^2\ge \frac{1}{2\pi M^2 exp(1)}$ so that Remark \ref{rem:gaussianbound} can be used to get $N(x,\norm{f_t})\le M$ for $x: |x|\ge|\tilde{\lambda}|$ for every $\norm{f_t}>0$. Pick $\delta:=\min(\frac{\epsilon}{3M},\frac{|\lambda|-|\tilde{\lambda}|}{3})$. So, we get
\begin{equation*}
    \int_{\lambda-\delta}^{\lambda+\delta}d\mu_{\Phi(f_t)} \le M \cdot 2\delta\le \frac{2\epsilon}{3}
\end{equation*}
which proves $\lambda \in \widetilde{\Gamma}$.\\
Since $0<\norm{f_{t_i}}\to 0$, $\mu_{\Phi(f_t)}$ does not have controlled spectral concentration at 0 on the right since one can choose a Gaussian with sufficiently small variance so that controlled spectral concentration fails. Indeed, this can be seen from the inequality:
\begin{equation}
    \int_{0}^{\sigma}\frac{e^{-\frac{x^2}{2\sigma^2}}}{\sqrt{2\pi}\sigma} \ dx\ge \int_{0}^{\sigma}\frac{e^{-\frac{1}{2}}}{\sqrt{2\pi}\sigma} \ dx =\frac{e^{-\frac{1}{2}}}{\sqrt{2\pi}}
\end{equation}
for any $\sigma>0$ where we used the inequality $e^{-\frac{x^2}{2\sigma^2}}\ge e^{-\frac{1}{2}}$ if $x^2\le \sigma^2$. So, we get $0 \notin \widetilde{\Gamma}$.  By $\mathbb{R} \setminus\{0\}=\widetilde{\Gamma} \subset \Gamma$, the proof is complete.
\end{proof}
\section{Uniform convergence of Spectral CDFs}
\label{sec:unifomCDF}
\subsection{Proof of Theorem \ref{thm:uniformconv}}
\label{sec:nonqntproof}
\begin{proof}
Step 1: Uniform tightness\\
We proceed using the steps in Corollary 1.2 from \cite{buchholzsaffirioschlein}. From Remark 1.6 in \cite{buchholzsaffirioschlein}, we have trace norm convergence of all reduced density matrices. So, we use Chebyshev's inequality
\begin{align*}
    \mathbb{P}_{e^{-iH_N t} \varphi_0^{\otimes N}} & \left(\frac{1}{\sqrt{N}}  d\Gamma_N(A-\langle \varphi_t, A \varphi_t\rangle) \le-l\right) \le \mathbb{P}_{e^{-iH_N t} \varphi_0^{\otimes N}}\left(\frac{1}{\sqrt{N}} |d\Gamma_N(A-\langle \varphi_t, A \varphi_t\rangle)| \ge l\right)\\
    &\le \frac{1}{N\cdot l^2} E_{e^{-iH_N t} \varphi_0^{\otimes N}}((d\Gamma_N(A-\langle \varphi_t, A \varphi_t\rangle))^2)\\
    &\le \frac{1}{Nl^2} \left( N  \frac{C(1)}{N}e^{K(1)|t|} + N^2 \frac{C(2)}{N}e^{K(2)|t|} \right)
\end{align*}
which holds for all $N$ greater than some $\tilde{N}_1$. One can also show that Gaussians are uniformly tight using Chebyshev so pick $l^2$ so that $\nu((-l,l)^c)\le \epsilon$ for $\nu \in \{\mu_{ D_t^{(p)}}\}_{p\ge \tilde{N}_1,t \in B} \cup \{\mu_{\Phi(f_t)}\}_{t \in B}$. We consider 3 cases $\lambda\le -l$, $\lambda\ge l$ and $\lambda \in (-l,l)$.\\\\
Step 2: Approximating function\\
For $\lambda \le -l$, by uniform tightness and using that $\nu$ are probability measures, we have $\sup_{t\in B}|\mu_{ D_t^{(p)}}({\bf 1}_{x\le \lambda})-\mu_{\Phi(f_t)}({\bf 1}_{x\le \lambda})| \le \epsilon$ as both terms can be at most $\epsilon$ and at least 0.\\
For $\lambda \ge l$, similarly, $\sup_{t\in B}|\mu_{ D_t^{(p)}}({\bf 1}_{x\le \lambda})-\mu_{\Phi(f_t)}({\bf 1}_{x\le \lambda})|\le \epsilon$ as both terms can be at most 1 and at least $1-\epsilon$.\\

For $\lambda\in(-l,l)$ since $\lambda \in \Gamma \cap \widetilde{\Gamma}$, using eventual controlled spectral concentration of $\mu_{D^{(N)}_t}$ at $\lambda$ on the right and controlled spectral concentration of $\mu_{\Phi(f_t)}$ at $\lambda$ on the right, $\exists \delta>0$ (picking the minimum of the two deltas) and $\tilde{N}_2$ such that $\nu((\lambda,\lambda+\delta))<\epsilon$ for $\nu \in \{\mu_{ D_t^{(p)}}\}_{t \in B_{\neq 0}} \cup \{\mu_{\Phi(f_t)}\}_{t \in B_{\neq 0}}$ for $p>\tilde{N}_2$. Let $L:=[-l,l]$ and $I:=(-\infty,\lambda]$. Using Lemma \ref{lemma:mollifierapproximation}, we define the function $h_L\in C_c^{\infty}(J)$ with $J:=(-l-\delta,\lambda+\delta)$ and $I^{\prime}:=(-l-\frac{\delta}{2},\lambda+\frac{\delta}{2})$ where $h_L$ has the properties:
\begin{equation}
        h_L|_{I^{\prime}}=1, \hspace{2cm} 0\le h_L\le 1
    \end{equation}
We define by $f_L$ the trivial extension of $h_L$ to $\mathbb{R}$ by extending it to be 0 on $\mathbb{R}-J$. Since $f_L\in C_c^{\infty}(\mathbb{R})$, its Fourier transform is a Schwartz function and by Theorem \ref{thm:otoclemma2.3} there exists some $\tilde{N}_3$ such that $\sup_{t\in B_{\neq 0}}|\int_{\mathbb{R}} f_L(d\mu_{ D_t^{(p)}}(x)-d\mu_{\Phi(f_t)}(x))|<\epsilon$ if $p>\tilde{N}_3$. Now we pick $p>max\{\tilde{N}_1,\tilde{N}_2,\tilde{N}_3\}$ in the following:
    \begin{align*}
        &\sup_{t\in B_{\neq 0}}|\mu_{ D_t^{(p)}}({\bf 1}_{x\le \lambda})-\mu_{\Phi(f_t)}({\bf 1}_{x\le \lambda})|=\sup_{t\in B_{\neq 0}}\left|\int_I d\mu_{ D_t^{(p)}}(x)-d\mu_{\Phi(f_t)}(x)\right|\\
       & = \sup_{t\in B_{\neq 0}}\left|\int_{x\le -l} d\mu_{ D_t^{(p)}}(x)-d\mu_{\Phi(f_t)}(x)+\int_{-l < x \le \lambda} d\mu_{ D_t^{(p)}}(x)-d\mu_{\Phi(f_t)}(x)\right|\\
       & \le \epsilon+ \sup_{t\in B_{\neq 0}}\left|\int_{-l <x\le \lambda} f_L (d\mu_{ D_t^{(p)}}(x)-d\mu_{\Phi(f_t)}(x))\right|\\
       & = \epsilon + \sup_{t\in B_{\neq 0}}\left|\int_{\mathbb{R}} f_L(d\mu_{ D_t^{(p)}}(x)-d\mu_{\Phi(f_t)}(x))\right.\\
       &-\left. \int_{x\le -l}  f_L(d\mu_{ D_t^{(p)}}(x)-d\mu_{\Phi(f_t)}(x)) - \int_{x>\lambda} f_L(d\mu_{ D_t^{(p)}}(x)-d\mu_{\Phi(f_t)}(x))\right|\\
       & \le 4 \epsilon +\sup_{t\in B_{\neq 0}} \left|\int_{\lambda+\delta>x>\lambda}  d\mu_{ D_t^{(p)}}(x)\right|+\sup_{t\in B_{\neq 0}}\left|\int_{\lambda+\delta>x>\lambda} d\mu_{\Phi(f_t)}(x)\right|  \\
       &\le 6 \epsilon
    \end{align*}
where second line is splitting the integral, third line using triangle inequality on the two splittings and uniform tightness. We add and subtract $-\int_{x\le -l}  f_L(d\mu_{ D_t^{(p)}}(x)-d\mu_{\Phi(f_t)}(x)) - \int_{x>\lambda} f_L(d\mu_{ D_t^{(p)}}(x)-d\mu_{\Phi(f_t)}(x))$ to get the fourth and fifth line. The sixth line results from using triangle inequality where the first integral is less than $\epsilon$ by Theorem {\ref{thm:otoclemma2.3}} and second integral less than $2\epsilon$ by uniform tightness and $f_L \le 1$. The seventh line results from $ D_t^{(p)}$ having eventual CSC and $\Phi(f_t)$ having CSC at $\lambda$ on the right.
\end{proof}


\subsection{Proof of Theorem \ref{thm:uniformconvquantitative}}
\label{subsec:quantitativepathwise}

\begin{proof}
    Step 1: Uniform tightness\\
Using the same steps as in step 1 from section \ref{sec:nonqntproof}, we get that for a big enough $\tilde{N}_1$
\begin{equation*}
    \nu((-\infty,-k])\le Ck^{-2} \ \norm{A}^2e^{K|t|} \le CL_1 \ \norm{A}^2 k^{-2}.
\end{equation*}
where $L_1:=\sup_{t\in B} e^{K|t|}$ for $\nu \in \{\mu_{D^{(N)}_t}\}_{N\ge \tilde{N}_1,t} \cup \{\mu_{\Phi(f_t)}\}_t$.
\\
Step 2: Approximating function\\
In this step, we use the idea of \cite{buchholzsaffirioschlein} where they proved the Berry-Esseen type CLT.\\
Using Theorem {\ref{thm:otoclemma2.3}}, we get for a function g which satisfies the assumptions of the theorem:
\begin{equation}
    |(\mu_{D^{(N)}_t}-\mu_{\Phi(f_t)})(g)|\le P_1 N^{-\frac{1}{2}} \norm{g}_{Fn} e^{e^{K_2 |t|}} \le P_1 N^{-\frac{1}{2}}L_2 \norm{g}_{Fn}
    \label{eq:quantitativethm2.3}
\end{equation}
where $L_2:=\sup_{t \in B} e^{e^{K_2 |t|}}$. The idea is to pick k depending on $N$ at the end so $\lambda\in [-k,k]$ from some k onwards. This is one part of the proof which makes the quantitative estimate not hold for the entire sequence and depend on N based on $\lambda$. We use the functions in Lemma \ref{lem:mollifierapproxCLT} for $\alpha=-k$ and $\beta=\lambda$ to approximate the characteristic function using the inequality: 
\begin{equation*}
    g_{-\epsilon}\le {\bf 1}_{(-k,\lambda]}\le g_{\epsilon}.
\end{equation*}
So, we get:
\begin{align*}
    (\mu_{D^{(N)}_t}-\mu_{\Phi(f_t)})&({\bf 1}_{(-k,\lambda]})\le \mu_{D^{(N)}_t}(g_{\epsilon})-\mu_{\Phi(f_t)}(g_{\epsilon})+\mu_{\Phi(f_t)}(g_{\epsilon})-\mu_{\Phi(f_t)}(g_{-\epsilon})\\
    &\le \int ds|\hat{g_\epsilon}|(s)(1+s^2)^{\frac{5}{2}}\hspace{0.3cm}P_1 L_2N^{-\frac{1}{2}}+\mu_{\Phi(f_t)}([-k-2\epsilon,-k+2\epsilon))\\
    &+\mu_{\Phi(f_t)}([\lambda-2\epsilon,\lambda+2\epsilon])\\
    &\le \int ds|\hat{g_\epsilon}|(s)(1+s^2)^{\frac{5}{2}}\hspace{0.3cm} P_1 L_2N^{-\frac{1}{2}}+8M_{\lambda}\epsilon\\
    &\le P_1 L_2 N^{-\frac{1}{2}}\tilde{B} \epsilon^{-1}|\lambda+k+2\epsilon| \left( \alpha_1(1+3\epsilon^{-2}+3\epsilon^{-4}+\epsilon^{-6})\right) +8M_{\lambda}\epsilon
\end{align*}
where we used equation (\ref{eq:quantitativethm2.3}) on the first two terms and overestimated the integral of $g_{\epsilon}-g_{-\epsilon}$ to get the second and third line. Keeping in mind that in the end we make $k$ big and $\epsilon$ small, if $M_{\lambda}^2\ge \frac{2}{\pi exp(1) \lambda^2}$ then we get the fourth line using Remark \ref{rem:gaussianbound}  which requires $|\lambda|>0$ and implies that $M_{\lambda}$ is the upper bound for the Gaussians for $x\in \mathbb{R}:|x|\ge|\frac{\lambda}{2}|$. We get the fifth line using Lemma \ref{lem:mollifierapproxCLT}. The choice of $k$ and $\epsilon$ again make the quantitative estimate not work for the entire sequence. Note that these bounds also work for the $\mu_{\Phi(f_t)}$ with $\norm{f_t}=0$. We get the bound for other direction in a similar way.
\begin{align*}
    (\mu_{D^{(N)}_t}-\mu_{\Phi(f_t)})&({\bf 1}_{(-k,\lambda]})\ge \mu_{D^{(N)}_t}(g_{-\epsilon})-\mu_{\Phi(f_t)}(g_{-\epsilon})+\mu_{\Phi(f_t)}(g_{-\epsilon})-\mu_{\Phi(f_t)}(g_{\epsilon})\\
    &\ge -\int ds|\hat{g_{-\epsilon}}|(s)(1+s^2)^{\frac{5}{2}}\hspace{0.3cm}P_1 L_2N^{-\frac{1}{2}}-\mu_{\Phi(f_t)}([-k-2\epsilon,-k+2\epsilon))\\
    &-\mu_{\Phi(f_t)}([\lambda-2\epsilon,\lambda+2\epsilon])\\
    &\ge -\int ds|\hat{g_{-\epsilon}}|(s)(1+s^2)^{\frac{5}{2}}\hspace{0.3cm} P_1 L_2N^{-\frac{1}{2}}-8M_{\lambda}\epsilon\\
    & \ge -P_1 L_2 N^{-\frac{1}{2}}\tilde{B} \epsilon^{-1}|\lambda+k+2\epsilon| \left( \alpha_1(1+3\epsilon^{-2}+3\epsilon^{-4}+\epsilon^{-6})\right) -8M_{\lambda} \epsilon
\end{align*}
Putting everything together with the triangle inequality, we get the bound:
\begin{align*}
    |(\mu_{D^{(N)}_t}-\mu_{\Phi(f_t)})&({\bf 1}_{(-\infty,\lambda]})| \le  CL_1 \ \norm{A}^2 k^{-2}\\
    &+\tilde{B}\epsilon^{-1}|\lambda+k+2\epsilon| \left( \alpha_1(1+3\epsilon^{-2}+3\epsilon^{-4}+\epsilon^{-6})\right) P_1 L_2N^{-\frac{1}{2}}+8M_{\lambda}\epsilon.
\end{align*}
Now we pick $k^2=\frac{D_2}{\epsilon}$ where $D_2=CL_1 \norm{A}^2$ to get the following estimate:
\begin{align*}
    |(\mu_{D^{(N)}_t}-\mu_{\Phi(f_t)})({\bf 1}_{(-\infty,\lambda]})| \le & \epsilon +4 \tilde{B}\sqrt{D_2} P_1 L_2N^{-\frac{1}{2}} \epsilon^{-\frac{3}{2}} \left( \alpha_1(1+3\epsilon^{-2}+3\epsilon^{-4}+\epsilon^{-6})\right) \\
    &+8\epsilon M_{\lambda}\\
    &=4 \tilde{B}\sqrt{D_2} P_1 L_2N^{-\frac{1}{2}} \epsilon^{-\frac{3}{2}} \left( \alpha_1(1+3\epsilon^{-2}+3\epsilon^{-4}+\epsilon^{-6})\right)\\
    &+ \epsilon(1+8M_{\lambda})
\end{align*}
where we have again assumed $\epsilon$ small enough. Pick $\epsilon=N^{-\alpha}$ for some $\alpha>0$ and for the convergence of the second term in the above expression:
\begin{equation*}
    \epsilon^{-\frac{15}{2}}N^{-\frac{1}{2}}=N^{7.5\alpha-\frac{1}{2}}
\end{equation*}
We pick $\alpha<\frac{1}{15}$ and get
\begin{equation}
    |(\mu_{D^{(N)}_t}-\mu_{\Phi(f_t)})({\bf 1}_{(-\infty,\lambda]})| \le N^{-\alpha}(1+8M_{\lambda})+32 \tilde{B}\alpha_1 \sqrt{D_2} P_1 L_2N^{-\frac{1}{2}+7.5\alpha} .
\end{equation}
So, we get $\tilde{\alpha}:=\max \{-\alpha,7.5\alpha-0.5\}$ and 
\begin{equation*}
C(M_{\lambda},L_2,P_1,D_2):=2 \cdot \max\{1+8M_{\lambda},32 \tilde{B}\alpha_1 \sqrt{D_2} P_1 L_2\}.
\end{equation*}
We use $\xi$ as a shorthand for $D_2$, $P_1$ and $L_2$ in the statement. Using $0<\alpha<\frac{1}{15}$, the optimal value of $\tilde{\alpha}=-\frac{1}{17}$.
\end{proof}
\section{Acknowledgements}
The author thanks Marius Lemm for fruitful discussions and helpful suggestions for presentation of this work, and Serena Cenatiempo for valuable advice on improving the exposition.

\section{AI declaration}
The result in the manuscript was developed in mid 2025 and also appears in the Master's Thesis of the author. It was not produced using Large Language Models (LLMs). Versions of ChatGPT upto GPT-6.2 Sol were used to scan the draft for typos, improve sentence structures and proof reading. An error was found in an edge case in a remark by GPT-6 Sol. The author takes full responsibility for the content in the manuscript. 
\appendix
\label{sec:Appendix}
\section{Non commutative probability theory}
\label{sec:NC probability theorylanguage}
In this section, we introduce non-commutative probability theory, prove the non freeness of the NC random process $D^{(N)}_t$ and recall the central limit theorems and invariance principle (IP) used in free and quantum probability theory from \cite{Nica-Spreicher} and \cite{bookonFCLT} using only unital linear functionals. We use NC to refer to non-commutative. The first idea of NC probability theory is to consider an expectation functional over an algebra rather than expectation defined by measures. 


\begin{definition} [Non-commutative probability space]
A non-commutative probability space is a pair $(\mathcal{A},\alpha)$ where $\mathcal{A}$ is a unital algebra over $\mathbb{C}$, with $1_{\mathcal{A}}$ as the identity element of $\mathcal{A}$, and $\alpha:\mathcal{A}\to \mathbb{C}$ is a linear functional with $\alpha(1_{\mathcal{A}})=1$. The function $\alpha$ is called the unital linear functional over the algebra $\mathcal{A}$.
\end{definition}
Elements of a non-commutative probability space are called non-commutative random variables. Now, we introduce the notion of convergence of a non-commutative random process in distribution from \cite{convindist}.
\begin{definition} [Convergence in Distribution]   
\label{defn:convindistncpt}
Let $(\mathcal{A}_n,\alpha_n)$ and $(\mathcal{A},\alpha)$ be non-commutative probability spaces for $n \in \mathbb{N}$. Let $\mathbb{T}$ be an index set. For each $n\in \mathbb{N}$, let $a_{t}^{(n)}\in \mathcal{A}_n$ $\forall t \in \mathbb{T}$  and $a_t \in \mathcal{A}$ $\forall t \in \mathbb{T}$ , we say that $(a_{t}^{(n)})_{t \in \mathbb{T}}\to (a_t)_{t \in \mathbb{T}}$ in distribution  if:
\begin{equation}
    \lim_{n\to \infty}\alpha_n \left(\prod_{j=1}^k a_{t_j}^{(n)}\right)=\alpha \left(\prod_{j=1}^k a_{t_j}\right)
\end{equation}
for every $k\in \mathbb{N}$ and $\forall t_1,...,t_k\in \mathbb{T}$ .
\end{definition}
 The above definition basically requires that all mixed moments converge. Now, we define the analogue of independence, called freeness, in NC probability theory.
\begin{definition}[Freeness]
    Let $\mathbb{T}$ be an index set. A collection of NC random variables or a NC random process, $(a_t)_{t\in \mathbb{T}} \subset \mathcal{B}$ is free with respect to the unital linear functional $\phi$, if for any finite collection of ${t_1,...,t_k} \in \mathbb{T}$, where the adjacent $t_j$s are different from each other (i.e. $t_{j}\neq t_{j+1}$ for all $1\le j\le k-1$), we have
    \begin{equation}
        \phi(\prod_{j=1}^{k} c_{t_j})=0
    \end{equation}
    if $\phi(c_{t_j})=0$ for all $1\le j\le k$, where $c_{l}$ are elements of the algebra generated by the identity element and $a_l$ for every index l. 
\end{definition}
Freeness is an important property in NC probability theory since it can be shown that random matrices under some assumptions converge in distribution to a free process. It is also a property that carries over to the limit under convergence in distribution which is proven in Lemma \ref{lem:freeconvdist} below. Notice that if $a\in \mathcal{B}$ then $\overset{\circ}{a}:=a-\phi(a)\mathbf{I}_{\mathcal{B}}$ has 0 expectation value (also called 'traceless') and is an element of the algebra generated by $a$ and $\mathbf{I}_\mathcal{B}$.
 
Note: We will abuse notation below where we consider a sequence of NC random variables in different NC probability spaces, so the 'traceless' notation always means traceless with respect to the unital linear functional of the NC probability space where the NC random variable is in.

\begin{lemma}
    Let $\mathbb{T}$ be some index set. Let $\{ T_t^{(N)}\}_{t \in \mathbb{T}}$ be a sequence of free NC random processes in NC probability spaces $(\mathcal{H}_N,\beta_N)$ with $N \in \mathbb{N}$. Let $\{ T_t\}_{t \in \mathbb{T}}$ be a NC random process in a NC probability space $(\mathcal{H},\beta)$. If $(T_t^{(N)})_{t \in \mathbb{T}}\to (T_t)_{t \in \mathbb{T}}$ in distribution then $T_t$ is also a free NC random process. 
    \label{lem:freeconvdist}
\end{lemma}
\begin{proof}
    Pick finite number of elements $\{t_i\}_{i\le k}\subset \mathbb{T}$ with $t_i\neq t_{i+1}$ for $1\le i \le k-1$ and let $c_{t_i}$ be elements of the algebra generated by $\mathbf{I}_{\mathcal{H}}$ and $T_{t_i}$ for all $i\le k$. We define $\{ d_{t_i}^{(N)}\}$ by substituting $T_{t_i}$ and $\mathbf{I}_{\mathcal{H}}$ in $c_{t_i}$ with $T^{(N)}_{t_i}$ and $\mathbf{I}_{\mathcal{H}_N}$ respectively. If $\beta(c_{t_i})=0$ for all $i \le k$ then:
    \begin{align}
        \beta(\prod_{i=1}^k c_{t_i})&=\lim_{N\to \infty}\beta_N(\prod_{i=1}^k  d_{t_i}^{(N)}) \notag\\
        &=\lim_{N\to \infty} \beta_N \left(\prod_{i=1}^k \left(\overset{\circ}{ d_{t_i}^{(N)}}+\mathbf{I}_{\mathcal{H}_N}\beta_N( d_{t_i}^{(N)})\right)\right) \notag\\
        &=\lim_{N\to \infty}\sum_{S\subset \{1,...k\}} \left(\prod_{j\in \{1,...,k\}-S}\beta_{N}( d_{t_j}^{(N)})\right) \beta_{N}\left(\prod_{j\in S}\overset{\circ}{ d_{t_j}^{(N)}} \right) \notag\\
        &=\sum_{S\subset \{1,...k\}} \lim_{N\to \infty}\left(\prod_{j\in \{1,...,k\}-S}\beta_{N}( d_{t_j}^{(N)})\right) \lim_{N\to \infty}\beta_{N}\left(\prod_{j\in S}\overset{\circ}{ d_{t_j}^{(N)}} \right) \notag\\
        &=\sum_{S\subset \{1,...k\}} \left(\prod_{j\in \{1,...,k\}-S}\beta( c_{t_j})\right) \lim_{N\to \infty}\beta_{N}\left(\prod_{j\in S}\overset{\circ}{ d_{t_j}^{(N)}} \right) \notag\\
        &=0+ \lim_{N\to \infty} \beta_{N}\left(\prod_{j\in \{1,...,k\}}\overset{\circ}{ d_{t_j}^{(N)}} \right) \notag\\
        &=0 \notag
    \end{align}
where we used convergence in distribution since each $d_{t_i}^{(N)}$ is obtained from the same polynomial expression in the first line. In the second line, we rewrote the NC random variables into its 'traceless' and 'trace' parts. The third line follows by expanding the product and using linearity of the unital linear functional. In the fourth line, the interchange of limit and finite sum is justified because each term converges by convergence in distribution. The fifth equality follows again from convergence in distribution. The sixth equality results from $\left(\prod_{j\in \{1,...,k\}-S}\beta( c_{t_j})\right)=0$ if $S\neq\{1,...,k\}$ and the last equality results from $\beta_{N}\left(\prod_{j\in \{1,...,k\}}\overset{\circ}{ d_{t_j}^{(N)}} \right)=0$  from the freeness assumption of $T_t^{(N)}$ and $\overset{\circ}{ d_{t_j}^{(N)}}$ being traceless with respect to $\beta_N$.
\end{proof}

\subsection{The process $D^{(N)}_t$ is not a sequence of free random processes}
\label{appendix:nonfreeprocess}
First, we show that $\{\Phi(f_t)\}_{t\in Q}$ is not a free random process for a suitable index set $Q\subset \mathbb{R}$.
\begin{lemma}
    Let $Q\subset \mathbb{R}$ be an uncountable set where $f_t \neq 0$ for all $t\in Q$. The NC random process $\{\Phi(f_t)\}_{t\in Q}$ is not free.
\end{lemma}
\begin{proof}
    We do this by contradiction. If $\{\Phi(f_t)\}_{t\in Q}$ is free then pick $q_1\neq q_2$ in Q and since $\alpha(\Phi(f_{q_1}))=0=\alpha(\Phi(f_{q_2}))$, we must have $\braket{f_{q_1}|f_{q_2}}=\alpha(\Phi(f_{q_1})\Phi(f_{q_2}))=0$ by freeness. But this gives us an uncountable orthogonal set of functions $\{f_{t}\}_{t \in Q}$ which is a contradiction since the Hilbert spaces we consider are separable.
\end{proof}
\begin{corollary}
    \label{rem:nonfreenessofsegal}
    Let $B$ be a bounded interval. If $f_{\tilde{t}}\neq0$ for some $\tilde{t} \in B$ then $\{D^{(N)}_t\}_{t \in B}$ is not a sequence of free random processes, even along subsequences.
\end{corollary}

\begin{proof}
  We prove in Lemma \ref{lem:f_tcont} that $t \to \norm{f_t}$ is continuous so if $f_{\tilde{t}}\neq 0$ for some $\tilde{t}$, then in an interval I around $\tilde{t}$, $f_t\neq 0$ for $t\in I$ and the assumption in the above lemma would be satisfied. We get $(D^{(N)}_t)_{t \in I} \to (\Phi(f_t))_{t \in I}$ in distribution from Theorem 2.6 from \cite{otocpaper}. So, if $\{D^{(N)}_t\}_{t \in I}$ was free, even for a subsequence, $\{\Phi(f_t)\}_{t\in I}$ would be free by Lemma \ref{lem:freeconvdist} which is a contradiction to the lemma above. Thus $\{D^{(N)}_t\}_{t \in I}$, and by extension $\{D^{(N)}_t\}_{t \in B}$, is not a sequence of free random processes even along subsequences.
\end{proof}

\subsection{Quantum probability theory and an invariance principle}
\label{sec:appendixmeasurelessIP}
\label{subsec:measurelessnotation}
Let us recall the CLT from \cite{Nica-Spreicher}, which we generalize slightly to allow us to formulate a CLT for NC random variables on different NC probability spaces.\footnote{In \cite{Nica-Spreicher}, the NC random variables are in the same NC probability space.} Let $(\mathcal{B}_N,\beta_N)$ be a sequence of NC probability spaces and $(\mathcal{B},\beta)$ a NC probability space. Let $a_{i}^{(N)}$ be elements of $\mathcal{B}_N$ such that $\beta_N(a_i^{(N)})=0$ for $i\in\mathbb{Z}$ and let $a\in \mathcal{B}$ denote the limiting random variable. Then we say $a_{i}^{(N)}$ satisfies a CLT if
\begin{equation}
    \frac{1}{\sqrt{N}}\sum_{i=1}^N a_i^{(N)}\to a \text{ in distribution.}
\end{equation}
This can be thought of as a convergence in moments statement. In \cite{Nica-Spreicher}, the limit $a$ is a NC random variable with Gaussian distribution \footnote{Certain NC random variables can be assigned a distribution naturally as in Definition \ref{def:CDFdefinition}.} or the semi-circular distribution which is a generalization of the normal distribution in free probability theory. In quantum probability theory, such CLTs have been proven in \cite{NC probability theoryclt2}, \cite{NC probability theoryclt4}. Another type of CLT, where the scaled and centered non-commutative random variables converge in a weak sense, has also been proven in \cite{NC probability theoryclt1}, \cite{NC probability theoryclt3}. Now we recall the notion of invariance principle from \cite{bookonFCLT}, \cite{accardiipnotbook}.\\
Using interpolation, we can define a sequence of NC random processes:
\begin{equation*}
    B_t^{(N)}:=\frac{1}{\sqrt{N}}\sum_{i=1}^{[Nt]}a_i^{(N)}\in \mathcal{B}_N
\end{equation*}
where [Nt] denotes the integer part of Nt. If $B_t\in \mathcal{B}$ and the correlations of the process $B^{(N)}_t$ converge to $B_t$, which is required to be a classical or quantum Brownian motion, in an appropriate sense then it is called an invariance principle. In our case, the limiting NC random process $\Phi(f_t)$ is not a Brownian motion but it does naturally generate a random process whose elements are CDFs of Gaussians. In \cite{accardibach}, such an invariance principle was first proven. We specify a particular type of convergence of correlations and refer to the corresponding invariance principle as the invariance principle.\\\\
We say $\{B^{(N)}_t\}_{t\in \mathbb{R}}$ and $\{B_t\}_{t\in \mathbb{R}}$ satisfy an invariance principle if $(B^{(N)}_t)_{t \in \mathbb{R}}\to(B_t)_{t \in \mathbb{R}}$ in distribution (Definition \ref{defn:convindistncpt}), i.e. all mixed moments converge. The multivariate CLT (Theorem 2.3 from \cite{otocpaper}) and Theorem 2.6 from \cite{otocpaper} are examples of such an invariance principle where the random process was obtained by Heisenberg time evolution and the solution to Hartree equation rather than by interpolation. Here, we reframe the multivariate CLT (Theorem 2.3) from \cite{otocpaper}.\footnote{The multivariate CLT results in many body quantum theory are stronger than the invariance principle statement as the convergence is uniform in time for $B$ bounded.}

\begin{theorem}[Invariance principle result]
    Let $g:\mathbb{R} \to \mathbb{C}$ be a function whose Fourier transform is defined and let $\hat{g}(x)(1+|x|^2)^{\frac{5}{2}} \in L^1(\mathbb{R})$. Let $\mathcal{B}_N$ be the unital algebra generated by $\{g( D_t^{(N)})\}_{t \in \mathbb{R}}$ and $\beta_N:\mathcal{B}_N\to \mathbb{C}$ be the map $B\to \braket{\Omega|B\Omega}$. Let $\mathcal{B}$ be the unital algebra generated by $\{g(\Phi(f_t))\}_{t \in \mathbb{R}}$ and $\beta:\mathcal{B}\to \mathbb{C}$ be the map $\tilde{B}\to \braket{\Omega|\tilde{B}\Omega}$. Then $(g( D_t^{(N)}))_{t\in \mathbb{R}} \to g(\Phi(f_t))_{t\in \mathbb{R}}$ in distribution and thus $\{g(D^{(N)}_t)\}_{t\in \mathbb{R}}$ and $\{ g(\Phi(f_t))\}_{t\in \mathbb{R}}$ satisfy the invariance principle.
    \label{lem:smoothconvindist}
\end{theorem}
\begin{proof}
    First we note that using the regularity conditions on $g$, we get that $g\in C_{\infty}(\mathbb{R})$\footnote{$C_{\infty}(\mathbb{R})$ is the space of continuous functions that decay at infinity.}. So g is bounded and the family of operators $\{g(D_t^{(N)})\}_{t \in \mathbb{R}}$ and $\{g(\Phi(f_t))\}_{t \in \mathbb{R}}$ is also bounded. Thus, $\mathcal{B}_N$ and $\mathcal{B}$ are algebras of bounded operators. Since $\Omega$ is normalized, $\beta_N$ and $\beta$ are unital linear functionals. Lastly, pick the index set $\mathbb{T}=\mathbb{R}$ and the result follows immediately from Theorem 2.3 from \cite{otocpaper}.
\end{proof}
We conclude by stating that other notions of invariance principles have been established in quantum probability theory  in \cite{qmfclt} and \cite{accardifcltanotherversion}.

\section{Auxiliary Results}
In this Appendix, we prove some intermediate steps used in the proofs and remarks in \ref{appendix:mollifier} and \ref{appendix:continuity}. Then, we prove some corollaries of Theorem {\ref{thm:otoclemma2.3}} in \ref{appendix:corofsmoothmixedmomentthm}.
\subsection{Smooth bump functions and an estimate}
\label{appendix:mollifier}
\begin{lemma}[Existence]
    Let $J \subset \mathbb{R}$ be open and consider $I^{\prime}$ open to be compactly contained in $J$ with $d:=dist(I^{\prime},\partial J)>0$. Then $\exists \eta \in C_c^{\infty}(J)$ such that
    \begin{equation}
        \eta|_{I^{\prime}}=1, \hspace{2cm} 0\le \eta\le 1.
    \end{equation}
    \label{lemma:mollifierapproximation}
\end{lemma}
\begin{proof}
We look at the standard symmetric mollifier which is smooth:
\begin{equation}
    m(x):=\begin{cases}
        c \cdot exp(-\frac{1}{1-x^2}) & |x|< 1\\
        0 & |x|\ge 1
    \end{cases}
\end{equation}
We pick $c$ such that $\int_{\mathbb{R}} m(x) dx=1$. Define $m_{\frac{d}{3}}(x):=\frac{3}{d}m(\frac{3x}{d})$ which makes it supported on the ball $B_{\frac{d}{3}}(0)$. Let $K:=\{x \in J : dist(x,I^{\prime})\le \frac{d}{3}\}$. Now, we define $\eta(x):=(1_{K}*m_{\frac{d}{3}})(x)$ and show that this is the required function.
\begin{align*}
    \eta(x)=\int_{K}m_{\frac{d}{3}}(x-y) dy
\end{align*}
We have $0\le \eta\le 1$ as $m$ is positive and normalized.\\\\
 If $x \in I^{\prime}\implies B_{\frac{d}{3}}(x)\subset K \implies \eta(x)=1$ and if $x\in J$ and $dist(x,K)>\frac{d}{3}$ then $\eta(x)=0$. Any real number at a distance of less than $d$ away from $I^{\prime}$ is contained in $J$. So, $S:=\overline{\{x \in \mathbb{R}:dist(x,K)\le \frac{d}{3}\}} \subset J$ and S is a compact set which contains the support of $\eta$.\\\\
Smoothness follows as differentiation under integral holds for $\eta$ and $m$ is smooth.  
\end{proof}
\noindent Now, we prove an estimate on such bump functions.
\begin{lemma}
    \label{lem:mollifierapproxCLT}
    Let $\alpha,\beta \in \mathbb{R}$ and $\alpha <\beta$. Using the same notation from Lemma \ref{lemma:mollifierapproximation}, we define the CSS functions on $\mathbb{R}$, $g_{\epsilon}:={\bf 1}_{[\alpha-\epsilon,\beta+\epsilon]}*m_{\epsilon}$ and $g_{-\epsilon}:={\bf 1}_{[\alpha+\epsilon,\beta-\epsilon]}*m_{\epsilon}$. We get the following estimates for $\epsilon>0$ such that $\alpha+\epsilon<\beta-\epsilon$:
    \begin{align}
        &\int |\widehat{g_{\epsilon}}(k)|(1+|k|^2)^{\frac{5}{2}}dk \le \tilde{B} \epsilon^{-1}|\beta-\alpha+2\epsilon| \left( \alpha_1(1+3\epsilon^{-2}+3\epsilon^{-4}+\epsilon^{-6})\right) \\
        &\int |\widehat{g_{-\epsilon}}(k)|(1+|k|^2)^{\frac{5}{2}}dk \le \tilde{B} \epsilon^{-1}|\beta-\alpha-2\epsilon| \left( \alpha_1(1+3\epsilon^{-2}+3\epsilon^{-4}+\epsilon^{-6})\right)
    \end{align}
\end{lemma}
where $\alpha_1:=\int da |\widehat{m}(a)||1+a^2|^{3}$ and $\tilde{B}>0$ is a constant.
\begin{proof}
First we compute the Fourier transform of the functions using that the Fourier transform of convolution is product of Fourier transform and the integral definition of Fourier transform also works for $L^2$ functions which are $L^1$, in this case $m_{\epsilon}$ and the characteristic functions.
\begin{align}
    &\widehat{g_{\epsilon}}(k)=(2\pi)^{\frac{1}{2}}\widehat{{\bf 1}_{[\alpha-\epsilon,\beta+\epsilon]}}\cdot \widehat{m_\epsilon}=\tilde{B} \frac{e^{-ik(\beta+\epsilon)}-e^{-ik(\alpha-\epsilon)}}{-ik}\widehat{m}(\epsilon k)\\
    &\widehat{g_{-\epsilon}}(k)=(2\pi)^{\frac{1}{2}}\widehat{{\bf 1}_{[\alpha+\epsilon,\beta-\epsilon]}}\cdot \widehat{m_\epsilon}=\tilde{B} \frac{e^{-ik(\beta-\epsilon)}-e^{-ik(\alpha+\epsilon)}}{-ik}\widehat{m}(\epsilon k)
\end{align}
where $\tilde{B}$ is the constant depending on the convention of Fourier transform. We get a pointwise bound using the mean value inequality for $e^{-iz}$:
\begin{align*}
    &|\widehat{g_{\epsilon}}(k)| \le |\tilde{B} \widehat{m}(\epsilon k)| |\beta-\alpha+2\epsilon| \\
    &|\widehat{g_{-\epsilon}}(k)|\le |\tilde{B} \widehat{m}(\epsilon k)||\beta-\alpha-2\epsilon|
\end{align*}
By a change of variables we can now get the bounds for the integrals:
\begin{align*}
    \int |\widehat{g_{\epsilon}}(k)||1+k^2|^{\frac{5}{2}}dk\le & \tilde{B}|\beta-\alpha+2\epsilon| \int \epsilon^{-1}|\widehat{m}(a)| \left|1+\frac{a^2}{\epsilon^2}\right|^{\frac{5}{2}} da \\
    &\le \tilde{B}|\beta-\alpha+2\epsilon| \int \epsilon^{-1}|\widehat{m}(a)| \left|1+\frac{a^2}{\epsilon^2}\right|^{3} da\\
    & \le \tilde{B}\epsilon^{-1}|\beta-\alpha+2\epsilon| \left( \alpha_1(1+3 \epsilon^{-2}+3 \epsilon^{-4}+\epsilon^{-6})\right)
\end{align*}
And similarly, we get
\begin{align*}
    \int |\widehat{g_{-\epsilon}}(k)||1+k^2|^{\frac{5}{2}}dk\le \tilde{B} \epsilon^{-1}|\beta-\alpha-2\epsilon| \left( \alpha_1(1+3 \epsilon^{-2}+3 \epsilon^{-4}+\epsilon^{-6})\right).
\end{align*}
\end{proof}

\subsection{Continuity of $t \to \norm{f_t}$}
\label{appendix:continuity}
In this section, we prove $t\to \norm{f_t}$ is continuous showing that $t \to f_t$ is strongly differentiable. So, we need to compute the time derivative of $\Theta(t;s)$. 
\begin{lemma}
    The time evolution of the Bogoliubov map $\Theta(t;s)$ as defined in equation (\ref{eqn:Bogoliubovmapsexpform}) is given by
    \begin{equation}
        \mathrm{i}\frac{d}{dt}\Theta(t;s)= \Theta(t;s) \mathcal{S}_t
        \label{eqn:contfidentity2}
    \end{equation}
   on $H^2(\mathbb{R}^3)$ where 
    \begin{equation}
    \mathcal{S}_t:=
        \begin{pmatrix}
            - h_{\varphi_t} -\tilde{K}_{1,t} & \tilde{K}_{2,t}\\
            -J\tilde{K}_{2,t}J & J(h_{\varphi_t}+\tilde{K}_{1,t})J
        \end{pmatrix}.
    \end{equation}
\end{lemma}
\begin{proof}
    The idea is to differentiate equation (\ref{eqn:CCRBogmap}) to get
    \begin{equation*}
    \frac{dA(\Theta(t;s)(f_1,f_2))}{dt}=\mathrm{i} \mathcal{U}_{\infty}^*(t;s)[\mathbb{H}(t),A(f_1,f_2)]\mathcal{U}_{\infty}(t;s)
         \label{contftidentity1}
    \end{equation*}
    where $f_1,f_2 \in H^2(\mathbb{R}^3)$. With a long and tedious computation, we get
    \begin{equation*}
        [\mathbb{H}(t),A(f_1,f_2)]=A((-h_{\varphi_t} -\tilde{K}_{1,t})f_1+\tilde{K}_{2,t}f_2,(Jh_{\varphi_t} J+J\tilde{K}_{1,t}J)f_2-J\tilde{K}_{2,t}Jf_1).
    \end{equation*}
    Notice that the terms in the argument of the generalized annihilation operator is exactly $\mathcal{S}_t(f_1,f_2)$. Using equation (\ref{eqn:CCRBogmap}), we get
    \begin{equation}
         A \left(\mathrm{i} \frac{d \Theta(t;s)}{dt}(f_1,f_2)\right )=A(\Theta(t;s)\mathcal{S}_t(f_1,f_2))
         \label{appendixeqn:timeevolofbog}
    \end{equation}
    and the desired equality follows from the fact that equation (\ref{appendixeqn:timeevolofbog}) holds when applied to $\Omega$ and any $h\in H^2(\mathbb{R}^3)$.
\end{proof}
Using the previous lemma, we can calculate the derivative of the operator $\mathcal{L}(t;0)$.
\begin{lemma}
    Let $\varphi\in H^2(\mathbb{R}^3)$. The time derivative of the operator $\mathcal{L}(t;s)$ is
    \begin{equation*}
        \mathrm{i} \partial_t (U(t;s)+JV(t;s))\varphi=(U(t;s)-JV(t;s))(-h_{\varphi_t}-\tilde{K}_{1,t}+\tilde{K}_{2,t}J)\varphi.
    \end{equation*}
\end{lemma}
\begin{proof}
    It is enough to compute the 1st components of both sides of equation (\ref{eqn:contfidentity2}). First we compute the LHS:
    \begin{equation*}
        \mathrm{i} \partial_t (\Theta(t;s)(\varphi,\overline{\varphi}))_{1}=\mathrm{i} \partial_t (U(t;s)+JV(t;s))\varphi
    \end{equation*}
    Then the RHS:
    \begin{align*}
        (\Theta(t;s)\mathcal{S}_t(\varphi,\overline{\varphi}))_1&=(\Theta(t;s)((-h_{\varphi_t}-\tilde{K}_{1,t}+\tilde{K}_{2,t}J)\varphi,(Jh_{\varphi_t}+J\tilde{K}_{1,t}-J\tilde{K}_{2,t}J)\varphi))_1\\
        &=(U(t;s)-JV(t;s))(-h_{\varphi_t}-\tilde{K}_{1,t}+\tilde{K}_{2,t}J)\varphi
    \end{align*}
\end{proof}
Now we compute the time derivative of $t \to f_t$. 
\begin{lemma}
    \label{lem:f_tcont}
    The evolution equation of $f_t$ is given by
    \begin{align}
    \begin{split}
        \frac{df_t}{dt}&=-i(U(t;0)-JV(t;0))(-h_{\varphi_t}-\tilde{K}_{1,t}+\tilde{K}_{2,t}J)q_t A \varphi_t\\
        &+\mathcal{L}(t;0)(-\braket{\varphi_t,A\varphi_t}\dot{\varphi_t}-\varphi_t \braket{\dot{\varphi_t},A\varphi_t}+q_t A\dot{\varphi_t})
    \end{split}
        \label{eqn:normf_t}
    \end{align}
    and the map $t\to \norm{f_t}$ is continuous.
\end{lemma}
\begin{proof}
     In order to use the formula computed above, we must first show that $A\varphi_t \in H^2(\mathbb{R}^3)$ as $q_t$ projects elements in $H^2(\mathbb{R}^3)$ to elements in $H^2(\mathbb{R}^3)$. Let $\psi_t:=(-\Delta+1)\varphi_t$. We get
    \begin{equation*}
        A\varphi_t=(-\Delta+1)^{-1}(-\Delta+1)A(-\Delta+1)^{-1}\psi_t.
    \end{equation*}
    Using $\norm{(-\Delta+1)A(-\Delta+1)^{-1}}\le C$, which means that it is a well defined bounded operator, we get $A\varphi_t \in H^2(\mathbb{R}^3)$. Computing the derivative of $f_t$ by product rule, we get equation (\ref{eqn:normf_t}). Since $t \to f_t$ is strongly differentiable, $t \to \norm{f_t}$ is continuous.
    
\end{proof}

\subsection{Corollaries of the multivariate CLT from \cite{otocpaper}}
\label{appendix:corofsmoothmixedmomentthm}
First, we observe a key fact. From the proof of Theorem 9.5 in \cite{solovejnotes}, it can be deduced that the solution operator $\mathcal{L}(t;0)$ is injective. So, the function $f_t:=\mathcal{L}(t;0)q_tA \varphi_t=0$ iff $\varphi_t$ is an eigenvector of A.
\label{rem:eigenvectorSolovej}
\begin{proof}[Proof of Corollary \ref{rem:corofsmoothmixedmoment}]
\begin{enumerate}[]
\item We prove by contradiction. If not, there exists a ball $\tilde{B}$ which does not intersect $\alpha_p$ for some $p$. Choose a non-zero, non-negative, smooth bump function g supported on $\tilde{B}$ and using Theorem {\ref{thm:otoclemma2.3}}, we have $0=\int_{\tilde{B}}g \ d\mu_{D^{(l)}_t} \to \int_{\tilde{B}} g  \ d\mu_{\Phi(f_t)}\neq 0$ for all $l \ge p$ since $d\mu_{\Phi(f_t)}$ are measures with Gaussian densities.\\
\item Choose $\delta>0$. Mass cannot escape to infinity using BEC of time evolved factorized states as in step 1 from Section \ref{sec:nonqntproof} which proves uniform tightness of the measures from some point in the sequence.\\
Now we prove that mass cannot remain in a compact set not containing 0. WLOG, $l>\delta$. Pick a CSS function $g_1$ equal to 1 on $(-l,-\delta)$ and equals 0 outside $(-l-1,-\frac{\delta}{2})$ given by Lemma \ref{lemma:mollifierapproximation}. By assumption $f_t=0$, so $\mu_{\Phi(f_t)}$ is the delta measure concentrated at 0 and using Theorem {\ref{thm:otoclemma2.3}} we get $\int_{\mathbb{R}}g_1 d\mu_{D^{(N)}_t} \to \int_{\mathbb{R}} g_1  d\mu_{\Phi(f_t)}=0$. The same argument can be repeated for $g_2$ equal to 1 on $(\delta,l)$ which equals 0 outside $(\frac{\delta}{2},l+1)$ given by Lemma \ref{lemma:mollifierapproximation}. The claim is then proven noticing the inequality
\begin{align*}
    \mu_{D^{(N)}_t}((-\delta,\delta)^c)&=\mu_{D^{(N)}_t}((-l,l)^c)+\mu_{D^{(N)}_t}((-l,-\delta])+\mu_{D^{(N)}_t}([\delta,l))\\
    &\le \mu_{D^{(N)}_t}((-l,l)^c)+\mu_{D^{(N)}_t}(g_1)+\mu_{D^{(N)}_t}(g_2).
\end{align*}
\end{enumerate}
\end{proof}

\end{document}